\documentclass[review]{elsarticle}
\usepackage[left=3.0cm, right=4.6cm]{geometry}
\usepackage{url}

\usepackage{xcolor}
\usepackage{layout}
\usepackage[retainorgcmds]{IEEEtrantools}
\usepackage{graphicx}
\usepackage{array}
\usepackage{tikz}
\usetikzlibrary{shapes.geometric}
\usepackage{setspace}
\usepackage[utf8]{inputenc}
\usepackage{verbatim}
\usepackage{tikz}
\usetikzlibrary{matrix,shapes,arrows,positioning,chains,decorations.markings,calc}
\usepackage{multirow}
\usepackage[para]{threeparttable}
\usepackage{footnote}
\usepackage{amsmath}
\usepackage{algorithm}
\usepackage{algpseudocode}
\usepackage{booktabs}
\usepackage{soul}
\usepackage{amssymb}
\usepackage{pifont}
\usepackage{booktabs}
\usepackage{amsfonts}
\usepackage{xcolor}
\usepackage{soul}

\newcommand{\add}[1]{\textcolor{black}{#1}}

\definecolor{chggreen}{rgb} {0.0,0.0,0.0}

\definecolor{orngcol}{rgb}{0.0,0.0,0.0}
\newcommand{\orng}[1]{\textcolor{orngcol}{#1}}

\definecolor{brncol}{rgb}{0.0,0.0,0.0}
\newcommand{\br}[1]{\textcolor{brncol}{#1}}

\newcommand{\blu}[1]{\textcolor{black}{#1}}

\definecolor{yelcol}{rgb}{0.00,0.00,0.00}
\newcommand{\yel}[1]{\textcolor{yelcol}{#1}}

\newcommand{\red}[1]{\textcolor{black}{#1}}

\begin{document}

\begin{frontmatter}

\title{Graph-based Machine Learning for Cascading Failure Severity Prediction in Wind-Integrated Power Systems}

\author[a]{Samita Rani Pani}
\address[a]{School of Electrical Engg.,  KIIT Deemed to be University, Bhubaneswar, Odisha, India - 751024}
\author[b]{Pallav Kumar Bera\corref{mycorrespondingauthor}}\cortext[mycorrespondingauthor]{Corresponding author}
\ead{pallav.bera@wku.edu}
\address[b]{School of Engg. and Applied Sciences, Western Kentucky University, Bowling Green, KY, USA - 42101}

\author[c]{Rajat Kanti Samal}
\address[c]{Department of Electrical Engg., Veer Surendra Sai University of Technology, Burla, Odisha, India - 768018}

\vspace{10mm}

\begin{abstract}
The increasing integration of wind power into conventional power grids introduces significant challenges to system stability and operational resilience. Assessing system vulnerability and accurately predicting cascade size have therefore become critical for ensuring reliable grid operation. 
This study proposes a data-driven framework for cascade size prediction in wind-integrated power systems by combining graph-theoretic metrics with advanced machine learning models. 
Cascading failures are simulated using an OPA-style model under both $N\!-\!1$ and $N\!-\!2$ contingencies on the  MATPOWER case30 test system. 
Load and wind uncertainties are incorporated through the Point Estimate Method to create diverse operating scenarios.
For each scenario, spectral metrics, including spectral radius and natural connectivity, along with centrality measures such as average degree, maximum degree, and closeness centrality, are extracted from post-contingency network topologies. \add{The most influential features are selected by permutation importance recomputed within each training fold and used to train tree- and boosting-based models, and Shapley Additive Explanations is applied to interpret how those models use the selected features.}
Results demonstrate that spectral-based indicators exhibit better predictive capability for cascade size \yel{than the centrality measures}\add{:} \orng{under group-wise validation the two spectral metrics alone reach macro F1-scores of $0.63$--$0.79$, against $0.50$--$0.54$ for three degree- and closeness-based centrality metrics}. \orng{Performance is reported  under group-wise cross-validation, in which every operating scenario of a contingency is held out together. Tree- and boosting-based learners then attain macro F1-scores of $0.61$--$0.84$, against $0.78$--$0.82$ under conventional stratified splitting. For $N\!-\!2$ contingencies a stricter line-disjoint partition, in which a test pair shares no line with any training pair, gives $0.55$ and $0.63$. }\br{ Six line-loading statistics outperform the spectral pair by 0.115–0.151 macro F1 across all four scenarios, although
at equal dimensionality the spectral pair is ahead.}
{Overall, the proposed framework provides \red{an interpretable approach for cascading failure prediction that, once trained, requires only the post-contingency power flow rather than a full cascade simulation}, offering valuable insights for enhancing the resilience of modern power systems with high renewable penetration.} 
\end{abstract}


\end{frontmatter}


\section{Introduction}
\red{Cascading} failure refers to a phenomenon in which initial failures in the power system trigger a chain reaction, ultimately leading to large-scale blackouts. These widespread outages can significantly hinder a country's social, economic, and industrial development. Several notable blackouts have been documented in the literature, including: the U.S. blackouts on July 2 and August 10, 1996; the North American blackout on August 14, 2003; the Italy blackout on September 28, 2003 \red{\cite{1525122}}; the European blackout on November 4, 2006; and the two major outages in India on July 30 and 31, 2012 \cite{grid2012}. The seriousness of these incidents has driven researchers to study and analyze previous blackout events, aiming to develop real-time proactive prediction models that can help prevent large-scale power outages. Accurately predicting the likelihood of cascading failures under specific operating conditions and contingencies enables Transmission System Operators to respond swiftly and effectively. Additionally, the anticipated growth in electricity demand and the increasing integration of intermittent renewable energy sources highlight the need to enhance the power grid's resilience against such failures \cite{GJORGIEV2022118193, XU2023108830}.

\subsection{Motivation}
The integration of renewable sources, particularly wind power, while essential for sustainable energy goals, introduces additional variability and uncertainty into system operation. This uncertainty can alter power flows, affect reserve margins, and increase the likelihood of stress conditions that trigger cascading events. Traditional reliability assessment methods are not designed to fully capture these evolving risks, as they often overlook the complex, nonlinear interactions that govern failure propagation. Recent advances in data analytics, machine learning, and topological metrics offer new opportunities to identify early warning signals of instability before failures propagate. The motivation for this study arises from the pressing need to leverage these advanced tools to develop robust, predictive frameworks that can assess vulnerability, enhance situational awareness, and support preventive decision-making in renewable-integrated grids.

\subsection{Research gaps and contributions}
Despite considerable progress in cascading failure analysis, limited work has focused on data-driven prediction of cascade size in wind-integrated power systems under uncertainty. Most existing studies rely on simplified DC-based models or consider deterministic operating conditions, thereby neglecting \br{the impact of load and wind variability}. \br{The spectral properties of the post-contingency network remain underexploited, interpretability and systematic feature selection are often absent, and $N\!-\!2$ conditions are rarely evaluated; Section~1.3 documents these gaps against the individual studies. Against this backdrop, the contributions of this work are as follows:}
 
\begin{itemize}
    \item \add{This study formulates} cascade size prediction as a supervised classification problem using post-contingency spectral graph metrics (spectral radius and natural connectivity) as primary predictive features in a wind-integrated power system. While prior studies such as \cite{8471213} and \cite{9000379} incorporate node degree and betweenness centrality, \add{we are not aware of prior work using the spectral decomposition of a flow-weighted post-contingency adjacency matrix for this purpose. \br{An ablation supports the choice (Table~\ref{tab:ablation}): the two spectral metrics alone outperform three centrality metrics under both validation protocols.}}
 
    \item An end-to-end uncertainty-aware pipeline chains the point estimate method, \red{OPA (ORNL--PSerc--Alaska) \cite{carreras2002}}-based cascade simulation and graph-theoretic feature extraction into a unified framework. \add{Its value lies in the combination rather than in any component: the contribution is their integration under a common evaluation protocol spanning two uncertainty sources and two contingency classes.} Studies such as \cite{ALIYAN2020106036} consider only a single contingency type, while \cite{ZHU2022117} incorporates wind uncertainty but does not model cascade propagation. \add{The simulation solves a full AC power flow at every stage, in contrast to the DC formulations predominant in this literature, and enumerates contingencies exhaustively --- all $41$ single-line and $820$ two-line outages for each of the $46$ operating scenarios.}
 
    \item \red{Shapley additive explanations (SHAP)}-based feature importance is applied across four scenario combinations ($N\!-\!1$ and $N\!-\!2$ contingencies under load and wind uncertainty) showing that spectral radius and natural connectivity consistently dominate degree-based measures\add{, with spectral radius ranking first under load uncertainty and natural connectivity first under wind uncertainty. The two are themselves strongly correlated ($r=0.87$--$0.96$) and largely redundant; SHAP is used as an explanatory attribution of model behaviour, not as evidence of a physical mechanism.}
 
    \item Feature augmentation is evaluated by comparing three- and four-feature configurations across all scenarios, \orng{under both validation protocols. Adding maximum degree yields a small but statistically significant improvement under load uncertainty when folds are drawn by stratified splitting (paired tests on identical folds, $p<0.01$), but the effect does not survive group-wise validation: the three-feature configuration equals or exceeds the four-feature one in three of the four scenarios.}
 
    \item \add{The learning pipeline is evaluated under a conventional stratified validation with fold-wise preprocessing in which normalisation, oversampling and feature selection are fitted only on training folds, with results reported as means and $95\%$ confidence intervals, compared against non-topological baselines and tested for pairwise significance. A group-wise validation by contingency yields the study's most consequential methodological finding: withholding all operating scenarios of a contingency together reduces macro F1 from $0.809$ to $0.555$ for $N\!-\!1$ load and from $0.806$ to $0.709$ for $N\!-\!2$ load, while leaving the wind scenarios unchanged. \orng{A second, stricter partition isolates the combinatorial overlap specific to $N\!-\!2$ events, whose $677$ usable pairs are drawn from only $41$ distinct lines: holding out lines rather than pairs reduces macro F1 further, to $0.546$ for $N\!-\!2$ load and $0.633$ for $N\!-\!2$ wind.} \br{A direct operational baseline of line-loading statistics is also reported (Section~5.3), against which the spectral representation is predictive but not competitive as a standalone one.}}
\end{itemize}

\subsection{Literature review}
When a power system undergoes initial disturbances and the likelihood of cascading failures arises, forecasting the characteristics of the cascade helps in assessing the system’s condition and determining suitable mitigation strategies. Such predictive analysis includes estimating the size of the cascade, its progression over time, and the paths and regions through which it may spread. The study in \cite{9183579} investigated cascade size distribution by considering the location of initial failures within different communities of the power system, using a Markov chain model to analyze the patterns. Similarly, \cite{9384281} examined how influential component failures affect the cascade size distribution using an influence-based modeling approach. Most existing studies on modeling the probability distribution of cascade sizes rely heavily on statistical and data-driven techniques, with limited use of Machine Learning (ML) approaches. Among the few available efforts, the study in \cite{8471213} employed methods like linear and polynomial regression, decision trees, and deep neural networks to estimate the total number of component failures following initial disturbances, incorporating topological metrics such as node degree and betweenness. In \cite{9163395}, an expectation-maximization algorithm was used to learn the interaction patterns among transmission lines, enabling the estimation of the likelihood of small, medium, or large cascade events based on line outages. In \cite{9000379}, ML algorithms were employed to classify cascading failures in power grids into no, small, and large cascades using a dataset generated from a custom simulation framework. The study utilized both operational and topological features and applied regression to predict the extent of failures. Similarly, \cite{10318644} investigates cascade severity and minimum cascade size using classification-based ML techniques, including decision trees, random forests, k-nearest neighbors, and artificial neural networks. This study highlighted that prediction accuracy was initially low at the onset of a cascade but improved significantly after the first few stages. In \cite{PANI2024}, several ML algorithms were employed to predict the onset time of cascading failures. The problem was formulated as a multi-class classification task where varying onset time categories were classified for UIUC 150-bus power system dataset. Recent studies have explored Graph Neural Networks to model cascading failures by capturing interactions between network components and predicting post-contingency system vulnerability \cite{karuna}.\\

\indent The most widely used methods for simulating cascading failure mechanisms are quasi-steady-state models, such as the OPA (ORNL-PSerc-Alaska) \red{\cite{carreras2002}} and Manchester \cite{NEDIC2006627} models. A more recent development in this category is the Cascades \cite{gjorgiev2019} model, which has been applied in studies for assessing the vulnerability of grid assets \cite{GJORGIEV2022108085} and for planning transmission system expansions \cite{GJORGIEV2022107685}. In recent years, there has been a growing interest in applying ML techniques to predict cascading failures. A decision tree algorithm was used to assess the vulnerability of the IEEE 39-bus test system, trained on data generated through DC power flow-based cascading failure simulations, as demonstrated in \cite{ALIYAN2020106036}. The study considered only one initial contingency and emphasized the need to develop separate ML models for different initial failures or combinations of simultaneous outages. The authors in \cite{ZHU2022117} proposed a convolutional neural network model to classify the initial events that trigger cascading failures in the IEEE 39-bus system with significant wind generation integration. However, the study did not consider the system's behavior following the initial contingency. In \cite{ABEDI2022107608}, a predictive approach was proposed to estimate the Post-Contingency Flow Overload (PCFO) associated with each potential line outage. The authors in \cite{9369017} generated a comprehensive dataset using a DC power flow-based cascading failure model that accounted for a broad range of initial outages. A graph neural network was then trained to accelerate the identification of cascading failure scenarios, which were further analyzed through physics-based simulations. A comprehensive review of cascading failure prediction and recovery in large-scale critical infrastructure networks was presented in \cite{LI2025107705}. The study in \cite{NAKHAEI2022109920} proposed a method for predicting link failures in complex networks using Bayesian Belief Networks (BBN) combined with Technique for Order of Preference by Similarity to Ideal Solution (TOPSIS). It identified key failure factors and modelled their interrelationships and weights to enable accurate failure prediction. In \cite{YANG2025128468}, a Graph Physics-Informed Attention Network (GPIAN) was proposed to predict cascading failures by integrating power grid physical laws with graph neural network attention mechanisms. A new risk assessment approach was presented in \cite{7285613}, where Random Chemistry was employed to identify critical contingencies causing cascading blackouts, and outage probabilities were used to estimate overall risk. In \cite{6915846}, a proactive blackout prediction model was developed for smart grid early warning systems, combining probabilistic evaluation of system performance with ML. A Support Vector Machine trained on historical data from steady and contingency states was used to forecast cascading failures, demonstrating effectiveness on the IEEE 30-bus system to enhance grid resilience. \add{Cavus et al. \cite{CAVUS2026128013} embed thermodynamic constraints in a composite loss for a climate-aware digital twin and use SHAP to verify physical consistency of PV, wind, and storage forecasts. In \cite{CAVUS2026128321}, the authors embed permutation-based feature attribution directly within model training for a stochastic MPC controller, linking forecast trustworthiness to constraint satisfaction under component degradation. Both studies integrate interpretability with model training rather than treating it purely as a post hoc check, which parallels the fold-wise permutation importance used here to select features; SHAP is applied separately, as a post hoc interpretation of the trained classifiers.} In \cite{cepeda2015}, a data-mining-based method was proposed to predict post-contingency vulnerability in real time using phasor measurement unit (PMU) data and empirical orthogonal functions (EOFs) for dynamic vulnerability region identification. A three-stage decision tree-based prediction model was proposed in \cite{7875092} to estimate the size of potential blackouts during cascading failures. The model used PowerFactory simulations and real-time brittleness indices from WAMS to classify blackout severity into three levels—$\alpha$, $\beta$, and $\gamma$ —demonstrated on the IEEE 39-bus and Iran 1063-bus systems. In \cite{8418424}, the Integrated Transmission Experience-based Propagation and Vulnerability (ITEPV) model was proposed to analyze cascading failure propagation in power systems by combining engineering principles with ML. Using Bayesian networks trained on simulated cascading failure chains under varying operating conditions and $N\!-\!1$ contingencies, the model effectively predicted likely failure paths. In \cite{LI2025110964}, a model was proposed to analyze the widespread correlations in $N-k$ cascading failures by examining power flow transfer similarity. In \cite{NAKAS2025110717}, an online framework was developed to identify the causes of cascading event sequences in power systems with integrated renewable generation, accounting for uncertainties in operating conditions, contingencies, and renewable output. In \cite{9960564}, a spatio-temporal Graph Convolutional Network (GCN)-based ML framework was proposed for predicting cascading failures in power systems with integrated renewable energy sources. In \cite{ZHU2023109359}, a risk assessment method for cascading failure sequences in AC/DC hybrid power grids was proposed by defining four quantitative indices based on topology, AC/DC interaction, power flow distribution, and AC support capacity. However, a closer examination of the existing literature reveals several critical gaps. Studies employing ML for cascade prediction, such as \cite{8471213,9000379,10318644}, rely primarily on operational features or degree-based topological metrics, without exploiting the spectral properties of the post-contingency network. Works incorporating wind uncertainty, such as \cite{ZHU2022117} and \cite{NAKAS2025110717}, do not extend their analysis to cascade size estimation under joint load-wind variability. Furthermore, studies evaluating \red{$N\!-\!2$} contingencies, such as \cite{LI2025110964} , do not couple this with uncertainty modeling or ML-based classification. \add{Studies applying SHAP-based interpretability to compare feature influence across several contingency types and uncertainty sources at once appear to be uncommon.} The present study is specifically designed to address this intersection.

\add{In \cite{samita_segan}, cascading and spectral graph indices were computed under load and wind uncertainty modelled by the point estimate method and used to rank transmission lines by vulnerability on the IEEE 30- and 57-bus systems; the output is an ordering of lines rather than a prediction of how far a cascade will propagate.} \br{That work and \cite{PANI2024} above therefore target a line ranking and a cascade onset time respectively; the present work predicts cascade size from post-contingency spectral and centrality metrics.}

\subsection{Organization of the paper}
The remainder of this paper is organized as follows. Section 2 formulates the cascade size prediction problem and introduces the framework used in this study. Section 3 describes the proposed methodology, including uncertainty modelling using the Point Estimate Method, contingency generation, and graph-based feature extraction, dataset preparation, and  SHAP-based analysis to explain the contribution of different network features to cascade prediction.  Section 4 describes the ML framework. Section 5 discusses the experimental results and compares the performance of various models under different contingency and uncertainty scenarios. Section 6 sets out the limitations of the study and the scope. Section 7 concludes the paper and highlights the key findings.

\section{Problem formulation}
The central objective of this study is to predict the cascade size resulting from \br{line-outage} contingencies in a power network by using spectral metrics and centrality measures as predictive features. In this framework, the cascade size serves as the target variable for ML models, while the selected features capture both the global structural vulnerability and the local criticality of the network under contingency conditions. A cascade is defined as a sequence of dependent outages triggered by an initial contingency, and in this work, the cascade size is quantified as the number of transmission lines that trip due to overloads following the initiating failure(s). This cascade size is obtained from simulations conducted using the OPA model. Larger cascade sizes correspond to higher vulnerability and indicate a greater risk of widespread blackouts.

Two categories of contingencies are considered in this study: $N\!-\!1$ contingencies, representing single line failures, and $N\!-\!2$ contingencies, representing double line failures. \br{Both are enumerated exhaustively rather than sampled, and the corresponding cascade sizes are computed using OPA.} To facilitate the prediction task, the cascade size is further categorized into discrete classes as:
\begin{equation}
Y_s \in \{\text{Class 0}, \ \text{Class 1}\}
\end{equation}
where each class represents a different level of cascade severity. The predictive features are derived from the post-contingency network topology after the initial outage but before the cascade evolves further. These features are grouped into two categories. The first group consists of spectral metrics, which provide global indicators of structural robustness. The second group consists of centrality measures, which capture node- or edge-level criticality. Based on these inputs, the problem is formulated as a supervised learning task, where a mapping is established between the feature vector and the cascade size:

\begin{equation}
f_s: \mathbf{X}_s \rightarrow Y_s, \quad s \in \red{\{\text{Load, Wind}\}}
\end{equation}


where $\mathbf{X}_s$ denotes the set of spectral and centrality features under scenario $s$, and $Y_s$ represents the corresponding cascade size. This formulation enables the development of predictive models that can estimate cascade severity directly from structural characteristics of the network. \red{The base case shown in Fig.~\ref{fig_methodology} is the nominal, deterministic operating point; it enters the load-uncertainty datasets as the mean-load scenario (Section~3.4), and no separate base-case results are reported.}

\section{Proposed framework}
\begin{figure}[!htb]
\centering
\scalebox{0.67}{
\begin{tikzpicture}[every node/.style={font=\small}]

\tikzset{
  box/.style    = {rectangle, draw, rounded corners, line width=0.65pt,
                   minimum width=3.2cm, minimum height=0.75cm, text centered},
  term/.style   = {box, fill=gray!15},     
  gen/.style    = {box, fill=blue!8},      
  sim/.style    = {box, fill=green!10},    
  ml/.style     = {box, fill=orange!12},   
  mlwide/.style = {ml, text width=7.0cm},
  decision/.style = {diamond, draw, aspect=2, line width=0.7pt,
                     text centered, fill=blue!8},
  arrow/.style  = {line width=0.7pt, ->, >=stealth}
}

\node (start) [term] at (0,0) {Start};
\node (scenario) [decision] at (0,-1.5) {Scenarios};

\node (base) [gen] at (-5.5,-3.0) {Base Case (No Uncertainty)};
\node (load) [gen] at (0,-3.0) {Load Uncertainty using \red{$2m$} PEM};
\node (wind) [gen] at (6.15,-3.0) {Wind Uncertainty using \red{$2m+1$} PEM};

\node (cont) [gen] at (0,-4.8) {Generate Contingencies};

\node (metrics) [sim] at (-3,-6.5) {Compute Spectral \& Centrality Metrics};
\node (opa) [sim] at (3,-6.5) {OPA Simulation};
\node (cs) [sim] at (3,-8.0) {Cascade Size};
\node (dataset) [sim] at (0,-9.3) {Dataset (Features + Labels)};

\node (split) [mlwide] at (0,-10.8)
  {Outer CV split: repeated stratified (5 folds $\times$ 5 repeats)
   \textbf{and} group-wise by contingency};
\node (pipe) [mlwide] at (0,-12.6)
  {Training fold only: Yeo--Johnson $\rightarrow$ fold-wise permutation
   feature selection $\rightarrow$ SMOTE $\rightarrow$ inner 3-fold
   hyperparameter search};
\node (train) [ml] at (0,-14.2) {Train ML Models};
\node (eval) [mlwide] at (0,-15.6)
  {Evaluate on untouched held-out fold (original class prevalence)};
\node (pred) [term] at (0,-17.0) {Cascade Size Classification};

\draw [arrow] (start) -- (scenario);
\draw [arrow] (scenario) -- (base);
\draw [arrow] (scenario) -- (load);
\draw [arrow] (scenario) -- (wind);
\draw [arrow] (base) -- (cont);
\draw [arrow] (load) -- (cont);
\draw [arrow] (wind) -- (cont);
\draw [arrow] (cont) -- (metrics);
\draw [arrow] (cont) -- (opa);
\draw [arrow] (opa) -- (cs);
\draw [arrow] (metrics) |- (dataset);
\draw [arrow] (cs) |- (dataset);
\draw [arrow] (dataset) -- (split);
\draw [arrow] (split) -- (pipe);
\draw [arrow] (pipe) -- (train);
\draw [arrow] (train) -- (eval);
\draw [arrow] (eval) -- (pred);

\end{tikzpicture}
}
\caption{Solution methodology.}
\label{fig_methodology}
\end{figure}
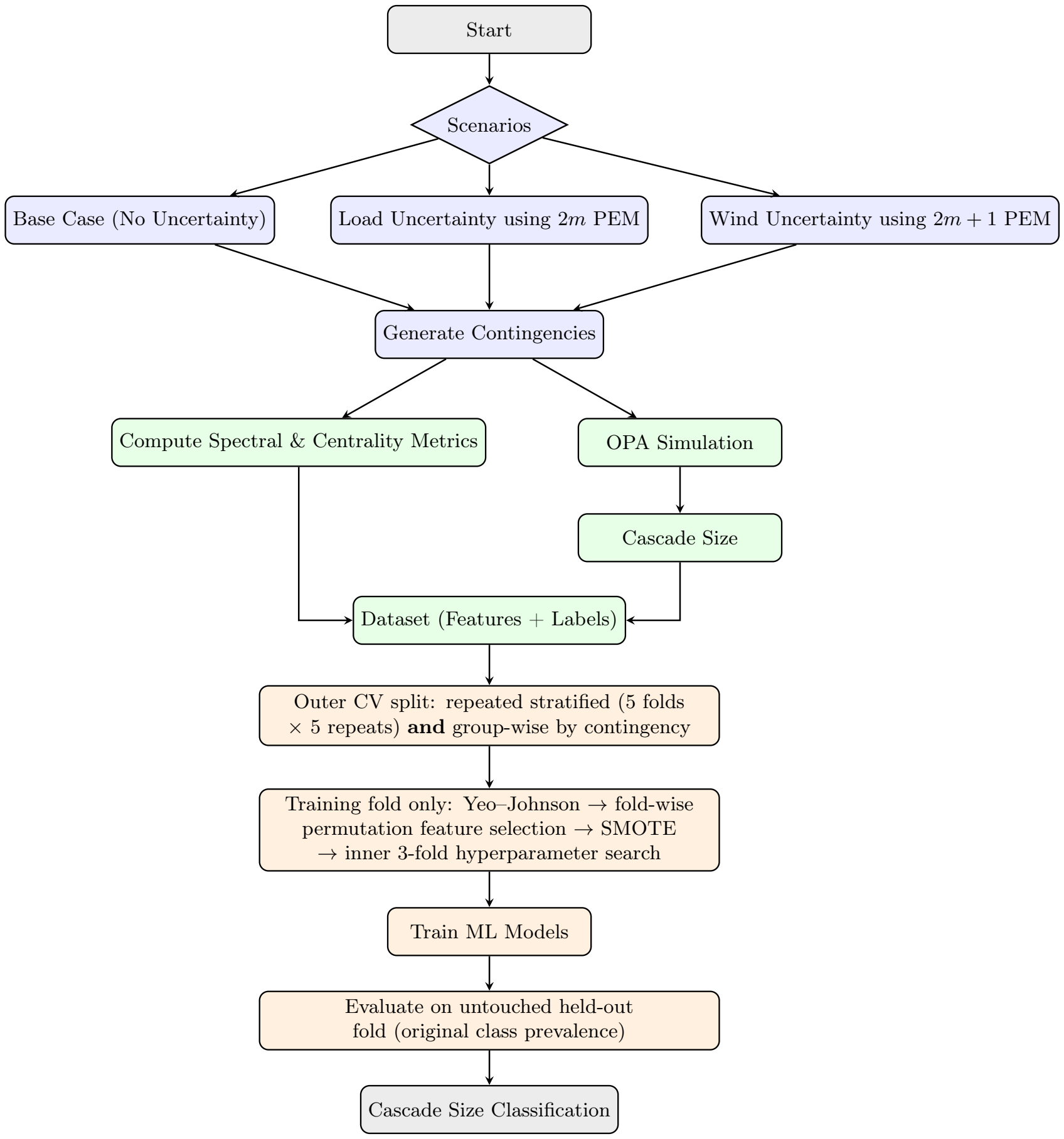

The proposed methodology integrates graph-theoretic analysis, cascading failure simulation, and ML to develop a predictive model for cascade size. The workflow is designed to generate ground-truth labels from OPA, extract vulnerability-related features from the post-contingency network, and train predictive algorithms that can generalize to unseen scenarios. Flow diagram of the proposed cascading failure prediction framework integrating uncertainty modeling, cascading simulation, graph-based feature extraction, and ML is detailed in Fig.\ref{fig_methodology}. \add{The remainder of this section follows the four stages of that framework in order: uncertainty modelling, which determines the operating scenarios to be studied (Section~3.1); cascade simulation, which generates the contingency outcomes and the cascade-size labels (Section~3.2); feature extraction, which computes the spectral and centrality descriptors of the post-contingency network (Section~3.3); and the learning pipeline, comprising dataset preparation and fold-wise feature selection (Section~3.4), interpretability analysis (Section~3.5) and the classifiers and evaluation protocol (Section~4).}

\subsection{Uncertainty modelling using the point estimate method}
In wind-integrated power systems, the primary sources of uncertainty arise from temporal variations in load demand and wind generation. Load uncertainty is typically modeled using a normal distribution, where the active power demand \red{$(P_d)$} follows a Gaussian profile, and the reactive power demand \red{$(Q_d)$} is derived assuming a constant power factor.
In this work, load and wind uncertainties are represented using normal and Weibull probability distributions, respectively. The probability density function (PDF) and cumulative distribution function (CDF) of the normal distribution are given in \eqref{eq_Npdf} and \eqref{eq_Ncdf}, where $\mu$ and $\sigma$ denote the mean and standard deviation. The normal distribution is symmetric with skewness $S_k = 0$ and kurtosis $K_u = 3$.

The wind speed is modeled using the Weibull distribution, whose PDF and CDF are given in \eqref{eq_Wpdf} and \eqref{eq_Wcdf}. Here, $k$ and $c$ represent the shape and scale parameters, respectively. These parameters govern the variability and magnitude of wind speed. The statistical moments of the Weibull distribution, including mean, standard deviation, skewness, and kurtosis, are provided in \eqref{eq_Wmean}--\eqref{eq_Wkur}, offering a complete characterization of wind variability.

\begin{IEEEeqnarray}{l}
\label{eq_Npdf}
f(P_d)=\frac{1}{\sigma \sqrt{2\pi}} 
exp\left[ -\frac{(P_d-\mu)^2}{2\sigma ^2} \right]
\end{IEEEeqnarray}

\begin{IEEEeqnarray}{l}
\label{eq_Ncdf}
F(P_d)=\int_{-\infty}^{P_d} \frac{1}{\sigma \sqrt{2\pi}}
\exp\left[ -\frac{(t-\mu)^2}{2\sigma^2} \right] \, dt
\end{IEEEeqnarray}

\begin{equation}
\label{eq_Wpdf}
f(v)=k\frac{v^{k-1}}{c^k}\exp\left(-\left(\frac{v}{c}\right)^k\right)
\end{equation}
\begin{equation}
\label{eq_Wcdf}
\add{F(v)=1-\exp\left(-\left(\frac{v}{c}\right)^k\right)}
\end{equation}

\begin{subequations}
\begin{align}
\label{eq_Wmean}
\mu=c\red{\cdot}\Gamma(1+1/k)\IEEEyessubnumber\\
\label{eq_Wsigma}
\sigma=c\red{\cdot}\left[\Gamma(1+2/k) - \Gamma^2 (1+1/k) \right]^{1/2}\IEEEyessubnumber\\
\label{eq_Wskew}
S_k =\frac{\Gamma(1+3/k)c^3 - 3\mu \sigma^2 - \mu^3 }{\sigma^3}\IEEEyessubnumber\\
\label{eq_Wkur}
\add{K_u=\frac{c^4\Gamma\left( 1 + \frac{4}{k} \right)-4 S_k \sigma^3 \mu - 6\mu^2 \sigma^2 - \mu^4}{\sigma^4}}\IEEEyessubnumber
\end{align}
\end{subequations}

\subsubsection{The $2m+1$ point estimate method}

To incorporate uncertainty efficiently, the \red{point estimate method (PEM)} is adopted. Compared to Monte Carlo simulation, PEM approximates probabilistic behavior using a limited number of deterministic evaluations, thereby reducing computational complexity.

In the $2m+1$ PEM framework, each uncertain variable is represented by three concentration points determined as
\begin{equation}
\red{x_{i,k}} = \mu_i + \zeta_{i,k}\sigma_i
\end{equation}
where $i = 1,2,\ldots,m$ \red{indexes the random variables, $m$ being their number,} and $k$ \red{indexes} the estimate points.

The location parameter $\zeta_{i,k}$ is given by
\begin{equation}
\zeta_{i,k} = \frac{S_{k,i}}{2} + (-1)^{3-k} \sqrt{K_{u,i} - \frac{3}{4}S_{k,i}^2}
\end{equation}

For the $2m+1$ scheme, $k=1,2$ correspond to off-mean points, while $\zeta_{i,3}=0$ represents the mean point. The associated weights are computed as
\begin{equation}
w_{i,k} = \frac{(-1)^{3-k}}{\zeta_{i,k}(\zeta_{i,1}-\zeta_{i,2})}, \quad k=1,2
\end{equation}
\begin{equation}
{w_{i,3} = \frac{1}{m} - \frac{1}{K_{u,i} - S_{k,i}^2}}
\end{equation}

\add{The two uncertainty sources are not treated identically. For the skewed wind variables, $\zeta_{i,k}$ and the weights are evaluated exactly from the Weibull skewness and kurtosis of each wind site using \eqref{eq_Wskew} and \eqref{eq_Wkur}. For the symmetric load variables, zero skewness and $K_{u,i}=m$ reduce the location parameters to \blu{$\zeta_{i,1}=+\sqrt{m}$ and $\zeta_{i,2}=-\sqrt{m}$} for every load bus, which avoids estimating higher-order moments separately for each of the 20 load buses.} \orng{This is the $2m$ point estimate scheme of Hong~\cite{HONG1998}, derived for probabilistic power flow by Morales and P\'erez-Ruiz~\cite{MORALES2007}, so the placement is a property of the scheme rather than an assumption about the load distribution. Under it the mean point carries no positive quadrature weight; the mean-load condition is nevertheless retained as an operating scenario to be simulated, giving $41$ load scenarios. The two sources therefore use different schemes deliberately: the skewed wind variables use the full $2m+1$ scheme with the Weibull moments evaluated exactly, the symmetric load variables the $2m$ scheme.}


Using these concentration points, $2m+1$ deterministic input vectors are constructed. For the $i^{th}$ variable, the input vector is defined as
\begin{equation}
X_j(i,k) = [\mu_1, \ldots, \mu_{i-1}, x_{i,k}, \mu_{i+1}, \ldots, \mu_m]
\end{equation}
and the mean input vector is given by
\begin{equation}
X_{2m+1} = [\mu_1, \mu_2, \ldots, \mu_m]
\end{equation}

Each input vector is used to solve a deterministic \red{optimal power flow (OPF)} problem, yielding output variables $Y_n(i,k)$. The statistical moments of the outputs are computed as
\begin{equation}
\mu_n = \sum_{i=1}^{m} \sum_{k=1}^{3} w_{i,k} Y_n(i,k)
\end{equation}
\begin{equation}
E[Y_n^2] = \sum_{i=1}^{m} \sum_{k=1}^{3} w_{i,k} \left(Y_n(i,k)\right)^2
\end{equation}
\begin{equation}
\sigma_n = \sqrt{E[Y_n^2] - \mu_n^2}
\end{equation}
where $\mu_n$ and $\sigma_n$ denote the mean and standard deviation of the $n^{th}$ output variable, respectively.

\orng{These quadrature weights and moment estimators characterise the output distributions of the point estimate method only; they are not carried into the learning pipeline. Every concentration point enters the dataset as a single, equally weighted sample, so the class prevalences of Table~\ref{tab:dataset} and all performance figures in Section~5 are properties of this deterministic set of operating conditions rather than probability-weighted performance under the assumed distributions. For the load variables, weighting would only remove the mean-load scenario, since the \red{$2m$} scheme gives every off-mean point the same weight and the mean point none; for wind, a probability-weighted evaluation is possible but not reported here.}
\subsection{Cascade simulation using an OPA-style fast-timescale model}
\br{Contingency scenarios are enumerated exhaustively rather than sampled, representing every possible initiating failure of the classes considered.} Two types of contingencies are considered: single line outages ($N-1$) and double line outages ($N-2$). For the $N-1$ case, each in-service branch is tripped individually and sequentially, resulting in 41 contingency events per PEM scenario on the 30-bus system. For the $N-2$ case, all unique pairs of in-service branches are enumerated using the combinatorial selection $\binom{41}{2} = 820$ pairs, and each pair is
evaluated as a distinct contingency event. All power flow computations within the cascade propagation loop are
performed using the AC power flow solver available in MATPOWER. \add{All power-flow and optimal-power-flow solutions use MATPOWER's default Newton--Raphson AC power flow (\texttt{runpf}) and default AC-OPF (\texttt{runopf}) with default tolerances and iteration limits. An OPF redispatch is attempted once the cascade has stabilised, not at every intermediate stage.} \orng{The solver sequence is: AC-OPF once per operating scenario at the base point, outside the event loop; an AC power flow for the post-contingency snapshot from which all features are computed; and, within each cascade step, an AC power flow at the top of the loop and again after island load shedding. \br{AC-OPF recurs only when the overload set is empty, hence at most once per event and never during propagation; this terminal redispatch is not reached if the cascade ends by divergence or at the step limit.}}\\
It is acknowledged that the classical OPA model, as originally formulated by Carreras et al.~\cite{carreras2002}, encompasses two coupled timescales: a slow engineering timescale governing long-term grid evolution driven by load growth and network upgrades, and a fast operational timescale governing cascade 
propagation through sequential overload-driven line tripping. The simulation framework adopted here corresponds to the fast-timescale operational component of OPA, in which cascading failures are triggered by initial contingencies, power flows are redistributed after each trip, and overloaded lines are removed iteratively until the system reaches a stable state. This operational cascade model is consistent with the fast-dynamics layer of OPA and has been widely adopted in the literature for generating cascading failure datasets for ML-based prediction~\cite{9369017,9000379}, where the 
objective is to characterize cascade severity under specific 
contingency and operating conditions rather than to study 
long-run grid evolution. 
\subsubsection{Line thermal limits and tripping rule}
Each transmission line $l$ is assigned a thermal rating
$\mathrm{RATE\_A}_{l}$ as specified in the MATPOWER case data for the 30-bus system. An overload threshold parameter \orng{$\alpha = 1.25$} is applied uniformly to all lines, so that line $l$ is flagged as overloaded and subject to tripping if:
\begin{equation}
    \red{S_l} \;>\; \alpha \cdot \mathrm{RATE\_A}_{l}, \qquad \alpha = \orng{1.25}
\end{equation}
where \add{\red{$S_l$}$=\sqrt{p_{fl}^{2}+q_{fl}^{2}}$ is the apparent power flow in line $l$.} \orng{In case30, $\mathrm{RATE\_A}_{l}$ is the continuous rating, and no separate short-term or emergency rating is provided. Accordingly, $\alpha=1.25$ is used as an assumed temporary-overload stress parameter relative to the continuous rating: a line is flagged for tripping when its apparent flow exceeds $125\%$ of $\mathrm{RATE\_A}_{l}$. This is a modelling assumption for the OPA-style simulation, not a calibrated emergency rating or a representation of actual protection-relay characteristics.} All lines satisfying the overload condition and currently in service are tripped simultaneously at each cascade stage. This simultaneous deterministic tripping rule where every
overloaded line trips within the same cascade step is a defining feature of the OPA model implemented here, distinguishing it from sequential or probabilistic tripping formulations. The post-contingency weighted adjacency matrix used for spectral and centrality feature extraction is constructed from the surviving in-service lines, with \red{fractional line loading} ($w_l$) as weight of the lines connected. The $w_l$ can be computed by using \eqref{line_PR}.
    
\begin{equation}
\label{line_PR}
w_l = \orng{\frac{|p_{fl}|}{\mathrm{RATE\_A}_{l}}}
\end{equation}

\orng{where $|p_{fl}|$ is the magnitude of the active power flow in line $l$ and $\mathrm{RATE\_A}_{l}$ its continuous rating, so that $w_l$ is the dimensionless fractional loading of the line. The tripping test uses the apparent flow \red{$S_l$}, whereas this weight uses the active flow.} 

\subsubsection{Islanding detection and treatment}
Following each set of line trips, the updated network topology is analyzed for electrical islands. Each island is treated independently in the subsequent load shedding step. Islands are not classified a priori as viable or
passive; instead, the generation capacity available within each island is evaluated numerically as described below, and load shedding is applied accordingly.

\subsubsection{Load shedding procedure}
Within each island $\mathcal{I}_{\mathrm{isl}}$, the total load demand $P_{d,\mathrm{tot}}$ and total available generation capacity $P_{g,\max,\mathrm{tot}}$ are computed as:
\begin{equation}
    P_{d,\mathrm{tot}} = \sum_{b \,\in\, \mathcal{I}_{\mathrm{isl}}}
                         P_{d,b}, \qquad
    P_{g,\max,\mathrm{tot}} = \sum_{b \,\in\, \mathcal{I}_{\mathrm{isl}}}
                               P_{g,\max,b}
\end{equation}
where $P_{d,b}$ is the active load demand at bus $b$ and
$P_{g,\max,b}$ is the aggregated maximum generation capacity at bus $b$. Two load shedding conditions are applied sequentially.

\textbf{Condition~1 --- No generation available:} If
$P_{g,\max,\mathrm{tot}} \leq 10^{-6}$\,MW, the island contains no usable generation. All load within the island is immediately shed by setting $P_{d,b} = 0$ for all $b \in \mathcal{I}_{\mathrm{isl}}$, and the total shed is recorded as $P_{d,\mathrm{tot}}$.

\textbf{Condition~2 --- Generation deficit:} If a generation deficit exists such that $P_{d,\mathrm{tot}} - P_{g,\max,\mathrm{tot}} > 10^{-6}$\,MW, proportional load shedding is applied uniformly across all load buses
in the island:
\begin{equation}
    P_{d,b}^{\mathrm{new}} \;=\; P_{d,b}
    \left(1 - \frac{P_{d,\mathrm{tot}} -
                    P_{g,\max,\mathrm{tot}}}{P_{d,\mathrm{tot}}}\right),
    \qquad \forall\, b \in \mathcal{I}_{\mathrm{isl}}
\end{equation}
The shedding fraction is clamped to the interval $[0,\,1]$ to prevent numerical infeasibility. Following load shedding, an AC power flow is re-solved on the updated network. If this power flow fails to converge, the cascade step is logged and the cascade for that event terminates immediately. If the island is self-sufficient
($P_{g,\max,\mathrm{tot}} \geq P_{d,\mathrm{tot}}$), no load shedding is applied and the power flow proceeds without modification.

\subsubsection{Stopping criteria}
The cascade propagation loop runs for a maximum of
$\mathrm{MAX\_STEP} = 30$ iterations per contingency event. Within this loop, the cascade terminates at a given stage under one of the following three conditions:

\begin{enumerate}

    \item \textbf{No overloads detected:} Following load shedding and AC power flow re-solution, no in-service line satisfies
    \red{$S_l$} $> \orng{1.25}\cdot\mathrm{RATE\_A}_{l}$. An OPF redispatch is then attempted on the post-cascade network as a final optimization step; if the OPF converges, the updated dispatch is adopted as the terminal state.

    \item \textbf{Power flow divergence:} The AC power flow solver
    fails to converge following load shedding at any cascade stage.
    The current stage is logged with zero additional trips and the
    event cascade terminates.

    \item \textbf{Maximum iteration limit reached:} The cascade has
    propagated through all 30 permitted stages without satisfying
    either of the above conditions.
\end{enumerate}

Upon termination under any condition, the cascade size for contingency event $e$ is computed as the total number of transmission line trips accumulated across all cascade stages due to thermal overload, excluding the initiating contingency lines:
\begin{equation}
    \mathrm{CascadeSize}_{e} \;=\;
    \sum_{\mathrm{step}=1}^{S_{e}}
    \mathrm{TrippedThisStep}_{\mathrm{step}}
\end{equation}
where $S_{e}$ is the number of cascade stages executed before
termination and $\mathrm{TrippedThisStep}$ is the count of lines tripped at each stage due to overload. This quantity serves as the target variable $Y_s$ for the supervised ML classification task. The complete simulation procedure is
summarized in Algorithm~\ref{alg:opa}.

\begin{algorithm}[!t]
\caption{OPA-style cascading failure simulation}
\label{alg:opa}
\footnotesize
\begin{algorithmic}[1]
    \Require MATPOWER case, contingency list,
             $\alpha=\orng{1.25}$, $\mathrm{MAX\_STEP}=30$
    \Ensure  Cascade size $\mathrm{CascadeSize}_{e}$,
             spectral and centrality features per event
    \State Solve AC-OPF (\texttt{runopf})
    \For{each contingency event $e$}
        \State Reset network to base operating point
        \State Remove initiating line(s); record in
               $\mathrm{all\_tripped}$
        \State \orng{Solve AC power flow}; build weighted adjacency matrix
               $A^{\mathrm{post}}$ with $w_l = \orng{\frac{|p_{fl}|}{\mathrm{RATE\_A}_{l}}}$
        \State Extract spectral metrics ($\rho_G$, $\lambda_G$) and
               \br{closeness $\bar{C}_C$} from $A^{\mathrm{post}}$
        \State \br{Extract degree measures ($\bar{k}$, $k_{\max}$) from the
               unweighted $\tilde{A}^{\mathrm{post}}$}
        \For{$\mathrm{step} = 1$ \textbf{to} $\mathrm{MAX\_STEP}$}
            \State \orng{Solve AC power flow on current network}
            \State Detect islands 
            \For{each island $\mathcal{I}_{\mathrm{isl}}$}
                \If{$P_{g,\max,\mathrm{tot}} \leq 10^{-6}$}
                    \State Shed all load in island
                \ElsIf{$P_{d,\mathrm{tot}} > P_{g,\max,\mathrm{tot}}$}
                    \State Apply proportional load shedding
                \EndIf
            \EndFor
            \State \orng{Re-solve AC power flow}; \textbf{if} diverges
                   $\rightarrow$ log, \textbf{break}
            \State Compute \red{$S_l$} $= \sqrt{p_{fl}^2 + q_{fl}^2}$
                   for all in-service lines
            \State Identify overloaded set:
                   $\mathcal{O} = \{l : \red{S_l} >
                   \orng{1.25}\cdot\mathrm{RATE\_A}_l\}$
            \If{$\mathcal{O} = \emptyset$}
                \State Attempt OPF redispatch; log zero trips;
                       \textbf{break}
            \Else
                \State Trip all lines in $\mathcal{O}$
                       simultaneously; update topology
                \State Log $|\mathcal{O}|$ trips for this step
            \EndIf
        \EndFor
        \State $\mathrm{CascadeSize}_{e} \leftarrow
               \sum_{\mathrm{step}} \mathrm{TrippedThisStep}$
    \EndFor
\end{algorithmic}
\end{algorithm}

\subsection{Feature extraction from post-contingency networks}
For each contingency scenario, the modified network topology is obtained immediately after the initial outage(s) but before further cascade propagation. From this post-contingency network, two groups of graph-theoretic features are computed:

    \subsubsection{Spectral metrics} Spectral graph analysis is an effective approach for examining the structural characteristics of networks through the eigenvalues and eigenvectors of matrices associated with the graph. By representing the network using an adjacency matrix and analyzing its spectral properties, it becomes possible to identify patterns related to connectivity, robustness, and overall system dynamics. \br{The vulnerability metrics in this study are obtained by the spectral decomposition of the weighted adjacency matrix of \eqref{line_PR}.}

The vulnerability metrics utilized in this research are as follows \cite{samita_segan}:
\begin{enumerate}
\item Spectral radius $\rho_{\mathcal{G}}$: It corresponds to the largest eigenvalue of the Adjacency matrix.
\item Natural connectivity $\lambda_{\mathcal{G}}$:

\begin{equation}
\lambda_{\mathcal{G}} = ln \left( \frac{1}{N} \sum_{i=1}^N e^{\lambda_i} \right)
\end{equation}

where $\lambda_i$ represents the $i^{th}$ eigenvalue of the Adjacency matrix. 
\end{enumerate}

The spectral radius $\rho_{\mathcal{G}}$ plays a crucial role in dynamic network processes, where a lower value indicates a more robust system \br{in the unweighted setting in which the metric is usually defined. In the flow-weighted matrix used here $\rho_{\mathcal{G}}$ rises with line loading as well as with connectivity, so a reduced value after an outage indicates lost transfer capacity rather than greater robustness, which is the sense in which Section~3.5 associates low $\rho_{\mathcal{G}}$ with larger cascades}. The metric $\lambda_{\mathcal{G}}$ assesses the weighted total of closed walks of all lengths, which helps in assessing the redundancy of other network paths.

\subsubsection{Centrality measures}  \add{Three standard aggregate centrality measures are computed}\br{, and not all on the same graph. The two degree measures use the unweighted graph $\tilde{A}$, where $\tilde{A}_{ij}=1$ whenever $A_{ij}>0$, so $k_i=\sum_{j}\tilde{A}_{ij}$ counts incident lines carrying non-zero flow rather than summing their loadings; closeness uses the weighted matrix, as below.} \add{\blu{The average degree $\bar{k}=\frac{1}{N}\sum_i k_i$ measures overall connectivity. The maximum degree $k_{\max}=\max_{i\in V} k_i$ identifies the most heavily connected hub.} \br{The closeness centrality of node $i$ is $C_C(i)=1/\sum_{j}d(i,j)$, where $d(i,j)$ is the shortest-path distance on the weighted matrix with the loadings $w_l$ used as path lengths, so closeness, unlike the degree measures, varies with the operating point. Where an outage disconnects the graph, unreachable pairs are assigned a distance of $N$ rather than infinity,} and its network average $\bar{C}_C=\frac{1}{N}\sum_i C_C(i)$ measures how short the \blu{loading-weighted} paths across the network are on average.}

\blu{The spectral metrics and closeness use the weighted matrix $A^{\mathrm{post}}$. Its edge weights $w_l = |p_{fl}|/\mathrm{RATE\_A}_l$ depend on the power flow, so they vary across PEM scenarios with load and wind. For the same topological outage, these three features therefore change with the operating point. The two degree measures use the unweighted graph. They depend only on topology and are the same in every operating scenario of an outage.}

\begin{figure}[htbp]
\centering
\includegraphics[width=0.45\linewidth]{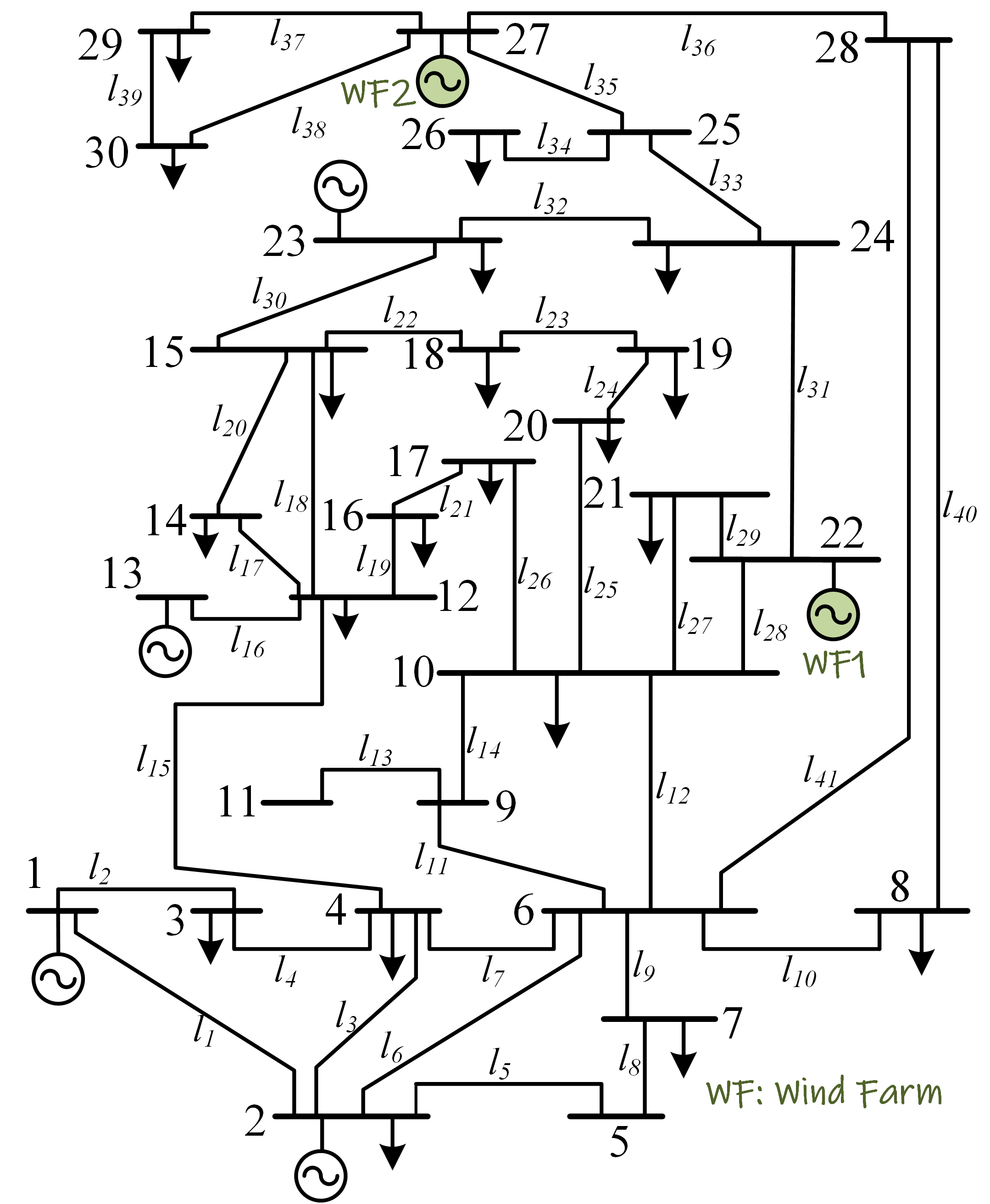}
\caption{MATPOWER case30 test system: 30 buses, 6 generators, 41 lines. Conventional units at buses 1, 2, 13 and 23, wind farms WF1 and WF2 at buses 22 and 27}
\label{fig_ieee30}
\end{figure}

\subsection{Data preparation and feature selection}

The proposed cascading failure prediction framework is evaluated on the case30 test system available in the MATPOWER simulation package, which consists of 30 buses, 6 generators, and 41 transmission lines. The system topology is illustrated in Fig. \ref{fig_ieee30}. The system has 20 load buses. For load uncertainty, 40 concentration-point scenarios are generated using the symmetric \red{$2m$} point estimate scheme, with the nominal mean-load condition retained as an additional operating scenario, yielding 41 scenarios. For wind uncertainty, two wind farms are integrated at two distinct buses by replacing two conventional thermal generators. Each wind farm consists of 50 wind turbines with a rated capacity of 1.5 MW per turbine, resulting in an installed capacity of 75 MW per wind farm and a total wind capacity of 150 MW. \add{The two wind farms replace the conventional generators at \orng{buses $22$ and $27$} of the MATPOWER case30 test system. Each aggregate wind farm is represented by a piecewise-linear power curve, with zero output below the cut-in speed of $3$~m/s, a linear ramp to rated power between cut-in and the rated speed of $12$~m/s, constant output at rated power between rated speed and the cut-out speed of $25$~m/s, and zero output above cut-out. Wind speed at each site follows a Weibull distribution with shape and scale parameters $k=2$, $c=10$~m/s for Wind Farm~1 and $k=2.2$, $c=12$~m/s for Wind Farm~2.} Based on this configuration, five point estimates are obtained to represent wind power variability under fixed load conditions. \add{Load uncertainty is modelled by assigning each of the 20 non-zero load buses a standard deviation equal to $10\%$ of its nominal demand.}
\br{Each contingency event is thus represented by a feature vector and the corresponding cascade size.}

\indent 
The original cascade size values were converted into a binary classification problem to identify the severity of cascading failures. 
\add{A single boundary of $4$ is applied to all four scenarios: cascade sizes in $[0,4]$ form Class~0 (self-arresting) and $[5,15]$ Class~1 (propagating). It was selected by sweeping every admissible integer cut-point and retaining the value that most nearly equalises the classes over the pooled load-uncertainty datasets, which hold the large majority of events. Otsu's method applied to the same histograms returns $3.5$ for $N\!-\!1$ load, $N\!-\!2$ load and $N\!-\!2$ wind and $5.5$ for $N\!-\!1$ wind. The boundary used is the class-balance value of $4$. It leaves the load datasets close to balanced ($35.6\%$ and $40.0\%$ Class~1) and the wind datasets imbalanced ($81.6\%$ and $79.9\%$), since wind-driven cascades concentrate at larger sizes; that residual imbalance is handled by \red{the Synthetic Minority Oversampling Technique (SMOTE)} during training.}

\begin{figure}[htbp]
\centering
\add{\includegraphics[width=5in]{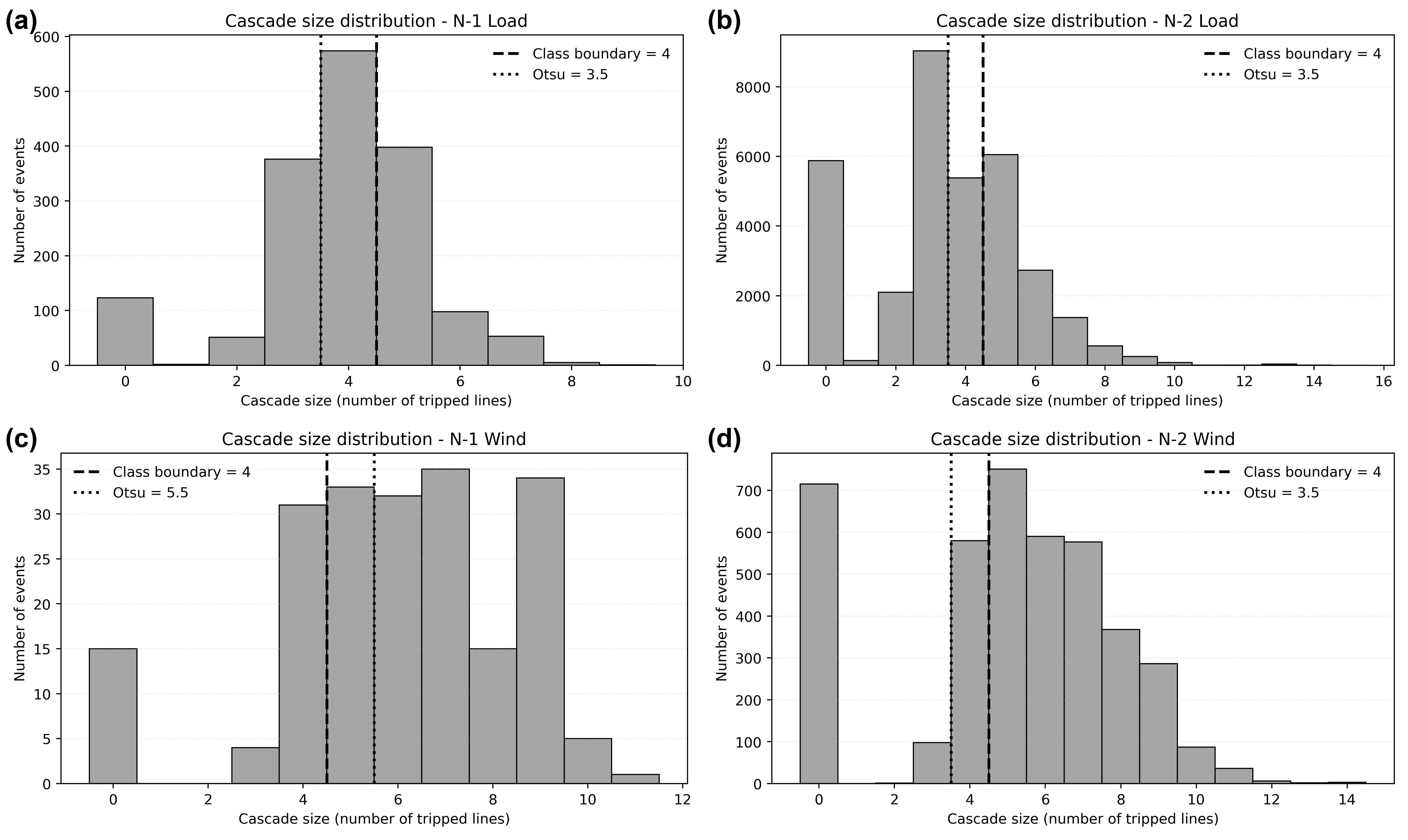}}
\caption{\add{Pooled cascade-size distributions: (a) $N\!-\!1$ load, (b) $N\!-\!2$ load, (c) $N\!-\!1$ wind, (d) $N\!-\!2$ wind.}}
\label{fig:hist}
\end{figure}

\add{Events are excluded only where the post-contingency power flow fails to converge and the features cannot be computed. No event was discarded as trivial or as total collapse\red{:} all cascade sizes fall within $[0,15]$, so \red{exclusion rules of that kind} do not restrict the present results, although they would on systems where full collapse occurs. Table~\ref{tab:dataset} reports the generated, discarded and retained counts with the resulting class distribution. The exclusion is structural rather than random: the same $3$ of $41$ single-line contingencies and $143$ of $820$ line pairs fail in every operating scenario ($7.3\%$ and $17.4\%$ of the respective lists). Every excluded event carries a Class~0 label, and the mechanism makes that label misleading: when an outage immediately fragments the network the power flow fails at the first stage, no further trips occur, and the event is recorded with cascade size zero despite being operationally severe. The excluded contingencies are therefore not benign, and the results describe the $38$ $N\!-\!1$ contingencies and $677$ $N\!-\!2$ pairs for which a converged operating point exists. Fig.~\ref{fig:hist} shows each pooled distribution with the adopted boundary and the Otsu value marked.}

\orng{The prediction task is accordingly narrowed: the models predict overload-propagation severity for contingencies that admit a converged post-contingency solution, and contingencies that fragment the network or render it infeasible lie outside the scope of the target variable. Shed load and island count are recorded per cascade stage and \red{included in the dataset}, so a severity label built on either is a direct extension; Section~6 identifies it as the most useful direction for further work.} \br{The five features of Section~3.3 enter the dataset as closeAvg\_post, degAvg\_post, degMax\_post, SpecR\_Post and NatC\_Post, each evaluated on the post-contingency network.}
Missing values were removed using row-wise deletion to ensure consistency between features and labels.

\begin{table}[htbp]
\centering
\caption{\add{Dataset size, discarded samples and class balance for each contingency and uncertainty scenario (boundary $=4$).}}
\label{tab:dataset}
\renewcommand{\arraystretch}{1.2}
\setlength{\tabcolsep}{4pt}
\small
\add{\begin{tabular}{lcccccc}
\hline
\textbf{Scenario} & \textbf{Generated} & \textbf{Discarded} & \textbf{Final} & \textbf{Class 0} & \textbf{Class 1} & \textbf{Class 1 (\%)} \\
 & \textbf{events} & \textbf{(PF fail)} & \textbf{$N$} & & & \\
\hline
$N\!-\!1$ Load & 1681  & 123  & 1558  & 1003  & 555   & 35.6 \\
$N\!-\!2$ Load & 33620 & 5863 & 27757 & 16659 & 11098 & 40.0 \\
$N\!-\!1$ Wind & 205   & 15   & 190   & 35    & 155   & 81.6 \\
$N\!-\!2$ Wind & 4100  & 715  & 3385  & 679   & 2706  & 79.9 \\
\hline
\end{tabular}}
\end{table}

\begin{figure}[ht]
\centering
\includegraphics[width=4.7in]{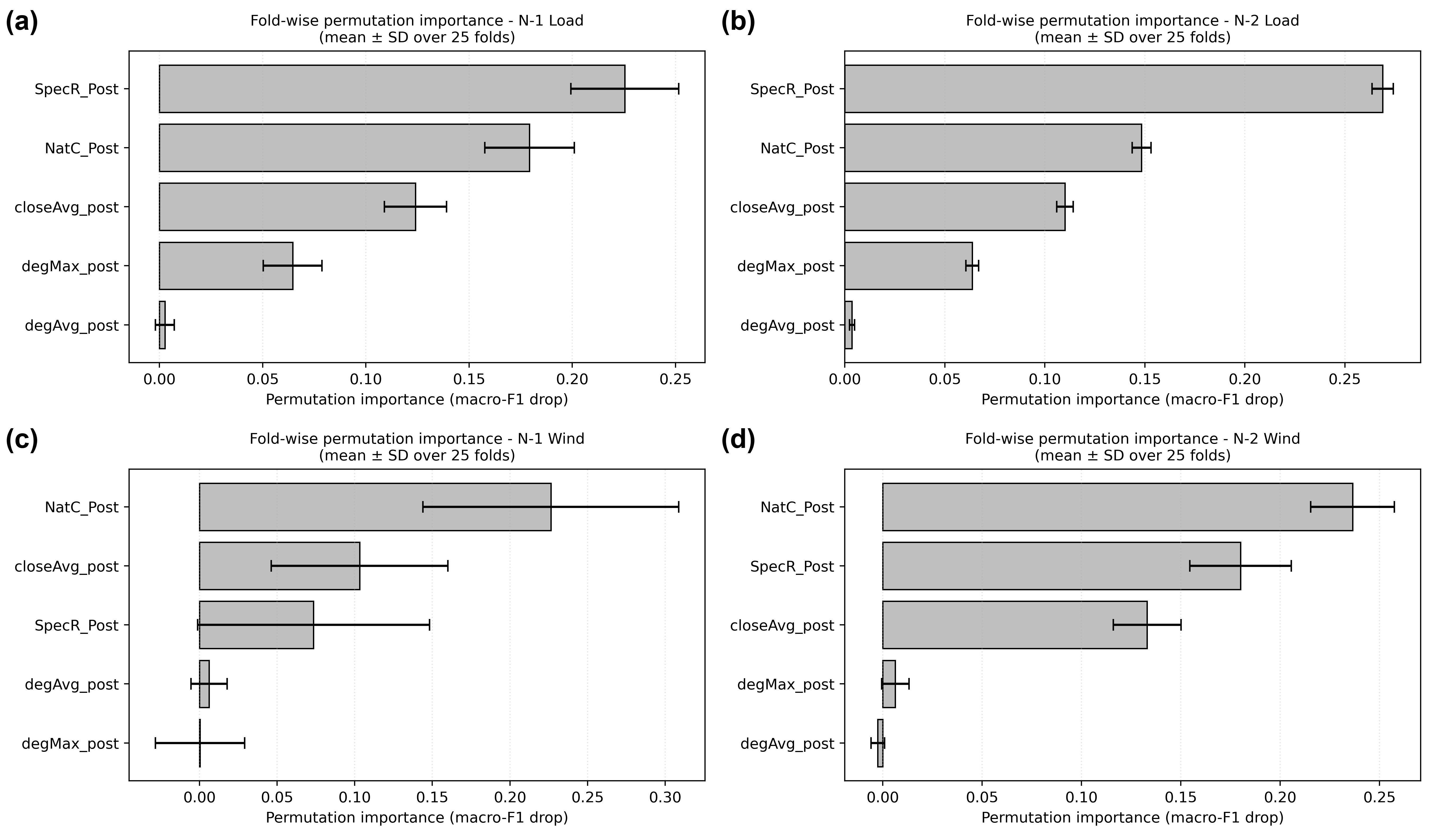}
\caption{\add{Fold-wise permutation importance of the five metrics.}}
\label{fig:feature}
\end{figure}

Feature selection techniques have been increasingly applied in power system analysis to identify the most influential variables and enhance the accuracy and interpretability of ML models \cite{BERA2026113034}.
Permutation feature importance analysis reveals that spectral radius (SpecR\_Post) and natural connectivity (NatC\_Post) consistently exert the greatest influence on cascade prediction across all operating scenarios. \add{Spectral radius ranks first in both load-uncertainty scenarios, whereas natural connectivity ranks first in both wind-uncertainty scenarios.} Average degree (degAvg\_post) exhibits the lowest importance, and therefore, the top three and four most influential features were retained for training the ML models to enhance generalization while reducing model complexity. Fig. \ref{fig:feature} shows the permutation feature importance of the network metrics across different contingency scenarios ($N\!-\!1$ and $N\!-\!2$) under load and wind variations.

\add{Permutation importance \br{for feature selection} is recomputed inside every outer training fold, using a model fitted on that fold alone and an internal hold-out partition drawn from it, so that no validation-fold label informs which features enter the model. \br{The importances plotted in Fig.~\ref{fig:feature} are a separate analysis, computed on the outer validation folds for interpretation only (Section~3.5).} The selection is highly stable: the subset \{SpecR\_Post, NatC\_Post, closeAvg\_post\} is chosen in $25$ of $25$ folds for $N\!-\!1$ load, $N\!-\!2$ load and $N\!-\!2$ wind, and in $17$ of $25$ folds for $N\!-\!1$ wind, whose smaller sample makes the ranking of the third feature less determinate.}

Feature normalization was performed using the Yeo–Johnson Power Transformation, which stabilizes variance and reduces skewness in the data. The dataset exhibited class imbalance, which can bias ML models toward the majority class.
To mitigate this issue, SMOTE was applied.
SMOTE generates synthetic minority samples by interpolating between existing minority samples:
A synthetic sample is defined as:
\begin{equation}
x_{new} = x_i + \delta (x_{nn} - x_i)
\end{equation}
where $x_i$ represents a minority class sample, $x_{nn}$ denotes one of its nearest neighbors, and $\delta$ is a random value sampled from a uniform distribution between 0 and 1. 
The training data was resampled to obtain balanced classes for both $N\!-\!1$ and $N\!-\!2$ conditions.

\add{SMOTE is applied to the extracted feature vectors. Each synthetic point is a convex combination of a real minority sample and one of its $k=3$ nearest like-class neighbours, hence lies within the convex hull of the observed minority class; Table~\ref{tab:smote} verifies this containment per feature. Resampling is confined to training folds, so all reported metrics are measured on real events at their original prevalence. The caveat is strongest for $N\!-\!1$ wind, where $28$ real minority samples per fold generate a further $96$, leaving three quarters of the minority training data interpolated. Table~\ref{tab:resampling} compares no resampling, class weighting, random oversampling and SMOTE on identical folds. For load uncertainty the four differ by at most $0.003$ macro F1, so the results do not depend materially on synthetic data, while SMOTE raises minority recall by about \blu{four to six} points at no cost. For wind uncertainty SMOTE improves minority recall by twelve and nine points but costs \blu{$0.008$ and $0.013$} macro F1, random oversampling attaining the best macro F1 for $N\!-\!1$ wind. The wind results therefore favour minority-class detection over aggregate macro F1.}

\add{One caveat applies specifically to maximum degree. This feature is integer-valued on the present network, taking values in $\{5,6,7\}$, and convex interpolation between two integers yields fractional values that do not correspond to any realisable node degree. The effect on a tree ensemble is limited, since such values merely fall between the split points induced by the real data, but it is a genuine departure from physical realisability and it does not arise with random oversampling, which duplicates real rows rather than interpolating. We record it here, and note in Section~6 that random oversampling is the preferable choice where a discrete feature is present.}

\begin{table}[htbp]
\centering
\caption{\add{Synthetic-sample audit, one training fold per scenario. Containment: every synthetic value lies inside the real minority range.}}
\label{tab:smote}
\renewcommand{\arraystretch}{1.2}
\setlength{\tabcolsep}{4pt}
\small
\add{\begin{tabular}{lcccccc}
\hline
\textbf{Scenario} & \textbf{Minority} & \textbf{Real min.} & \textbf{Synthetic} & \textbf{\% of} & \textbf{\% of} & \textbf{Contained} \\
 & \textbf{class} & \textbf{per fold} & \textbf{created} & \textbf{train set} & \textbf{minority} & \\
\hline
$N\!-\!1$ Load & 1 & 444  & 358  & 22.3 & 44.6 & yes \\
$N\!-\!2$ Load & 1 & 8877 & 4450 & 16.7 & 33.4 & yes \\
$N\!-\!1$ Wind & 0 & 28   & 96   & 38.7 & 77.4 & yes \\
$N\!-\!2$ Wind & 0 & 544  & 1620 & 37.4 & 74.9 & yes \\
\hline
\end{tabular}}

\add{\begin{minipage}{\linewidth}\footnotesize
In every scenario synthetic samples span a strictly narrower region than
real minority samples in each continuous feature.
\end{minipage}}
\end{table}

\add{Normalisation, oversampling, feature selection and hyperparameter search are all encapsulated in a single pipeline that is fitted independently on each training fold, so that the Yeo--Johnson transformation and SMOTE never observe validation data and the validation folds retain their original class distribution. Model evaluation uses \textit{Repeated Stratified $K$-Fold Cross Validation} with five folds and five independent repeats, giving 25 outer evaluations per model; reported values are means over these 25 folds together with $95\%$ confidence intervals obtained from the Student $t$ distribution, rather than the spread across the five folds of a single split.}

\add{Because every contingency is simulated once per operating scenario, the resulting samples are not independent: the same line outage appears in 41 load scenarios or 5 wind scenarios with different power-flow-weighted feature values. To quantify the effect of this dependence, a second evaluation uses \textit{Stratified Group $K$-Fold} cross-validation with the contingency index as the grouping variable, so that all operating scenarios of a given contingency fall entirely within either the training or the validation partition of each fold. Both sets of results are reported in Section~5.}

\subsection{SHAP-based interpretability of cascade prediction}
SHAP has also been used to interpret the influence of network features on cascade size prediction. SHAP is a game-theoretic approach that assigns each feature a contribution value based on its marginal effect on the model output. SHAP decomposes a given prediction $f(x)$ as:

\begin{equation}
f(x) = \phi_0 + \sum_{i=1}^{M} \phi_i
\end{equation}

where $\phi_0$ is expected model output, $\phi_i$ is Shapley value of feature $i$, and $M$ is the number of features.

Each Shapley value is computed using the following equation:

\begin{equation}
\phi_i = \sum_{S \subseteq F \setminus \{i\}} 
\frac{|S|!(M-|S|-1)!}{M!} 
\left[ f(S \cup \{i\}) - f(S) \right]
\end{equation}

\begin{figure*}[ht]
\centering
\includegraphics[width=5.5in]{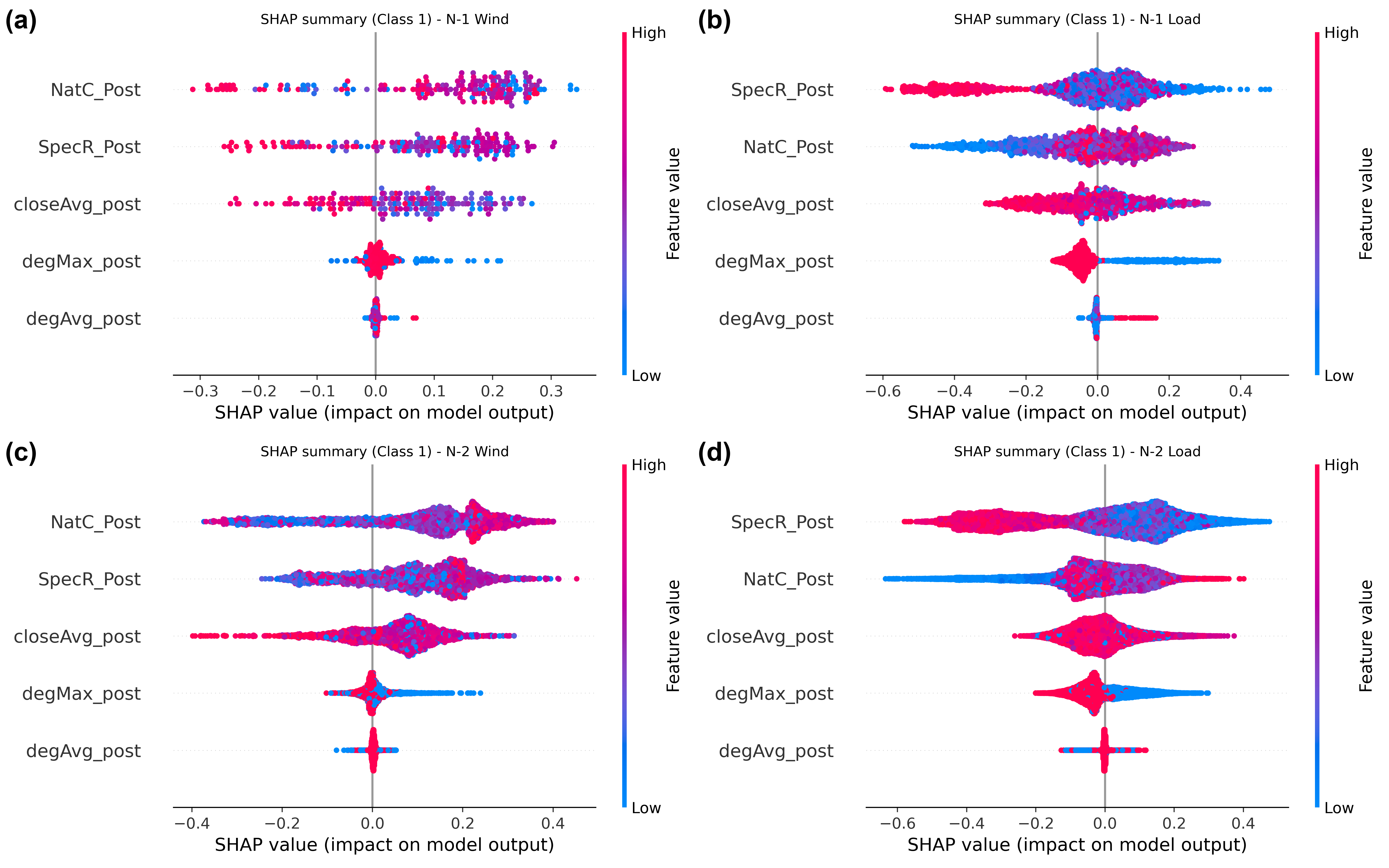}
\caption{SHAP summary plots\red{: (a) $N\!-\!1$ wind, (b) $N\!-\!1$ load, (c) $N\!-\!2$ wind, (d) $N\!-\!2$ load}. Positive values favour large cascades.}
\label{fig: n1n2}
\end{figure*}

Since the proposed framework employs tree-based models the SHAP values are computed using TreeExplainer \cite{lundberg2017shap}. This derives the Shapley values analytically by traversing the tree structure. \add{To avoid attributing the model's behaviour on data it has already seen, both the permutation importances of Fig.~\ref{fig:feature} and the SHAP values of Fig.~\ref{fig: n1n2} are obtained fold-wise: a Random Forest is fitted on each training fold and the attributions are evaluated on the corresponding held-out fold, with the resulting values pooled across folds. The interpretability models are deliberately kept untuned, and are therefore distinct from the tuned classifiers benchmarked in Section~5.}
Here, SHAP values were computed for Class 1 which correspond to larger cascade events. So, positive SHAP values mean that a feature helps predict big cascades, while negative values mean that it helps predict small cascades, or Class 0.

Figure \ref{fig: n1n2} presents SHAP summary plots for four operating scenarios:  $N\!-\!1$ and $N\!-\!2$ contingencies under wind and load variations. Each plot shows both the importance and directional impact of the 5 features considered.

\add{For $N\!-\!1$ wind variation, natural connectivity (NatC\_Post, mean $|$SHAP$| = 0.178$) is the feature the model relies on most, followed by spectral radius (SpecR\_Post, $0.139$) and average closeness centrality (closeAvg\_post, $0.098$); the degree-based metrics contribute an order of magnitude less ($0.023$ and $0.004$) (Fig.~\ref{fig: n1n2}(a)). Lower spectral radius values are associated with predictions of larger cascades. The same ordering holds for $N\!-\!2$ wind variation, with natural connectivity at $0.175$, spectral radius at $0.130$ and closeness centrality at $0.088$ (Fig.~\ref{fig: n1n2}(c)).}

\add{Under load variation the ordering reverses, with spectral radius ranking first in both contingency classes: $0.146$ against $0.126$ for natural connectivity and $0.098$ for closeness centrality under $N\!-\!1$ (Fig.~\ref{fig: n1n2}(b)), and $0.186$ against $0.103$ and $0.065$ under $N\!-\!2$ (Fig.~\ref{fig: n1n2}(d)). Maximum degree is also more influential under load variation ($0.075$ and $0.060$) than under wind variation ($0.023$ and $0.019$). \blu{This matches the small gain from this fourth feature for the load datasets under stratified validation (Section~5.3). That gain does not survive group-wise validation.} The broader spread of SHAP values under $N\!-\!2$ indicates greater variability in the model's use of these features under severe contingencies.}

 \add{SHAP values quantify how the trained classifier uses its inputs; they are an attribution of model behaviour and not a demonstration of physical causality. With that caveat, the attributions admit a plausible interpretation in terms of power-flow redistribution.} A lower spectral radius indicates fewer strong alternative transfer paths, so flow from a tripped line concentrates onto a limited set of remaining corridors, driving them past the trip threshold and sustaining the cascade\add{, which is consistent with the model associating low spectral radius with larger predicted cascades}. Higher natural connectivity, reflecting greater redundancy of parallel routes, allows post-trip flow to spread among more electrically coupled neighbors, propagating overloads across a wider region under \red{$N\!-\!2$} stress. \blu{Closeness uses the line loadings as path lengths, so it does not measure electrical distance. A high value means that buses are linked through lightly loaded paths. Such paths leave headroom for redistributed flow, and the SHAP values of closeness should be read in that sense.}

\add{The two spectral metrics should not, however, be read as independent and competing influences. Natural connectivity, $\lambda_{\mathcal{G}}=\ln\!\big((1/N)\sum_i e^{\lambda_i}\big)$, is dominated by the leading eigenvalue, so for a network with a well-separated spectral gap $\lambda_{\mathcal{G}} \approx \rho_{\mathcal{G}} - \ln N$, and both quantities increase with line loading in the flow-weighted adjacency matrix. Measured on the datasets used here, the two features are strongly correlated in every scenario, with Pearson coefficients of $0.87$, $0.88$, $0.94$ and $0.96$ and Spearman coefficients of $0.86$, $0.87$, $0.87$ and $0.90$ for $N\!-\!1$ load, $N\!-\!2$ load, $N\!-\!1$ wind and $N\!-\!2$ wind respectively. Because Shapley attributions are not uniquely determined for strongly correlated inputs and may distribute credit between them with opposing signs, the opposite directions obtained for $\rho_{\mathcal{G}}$ and $\lambda_{\mathcal{G}}$ are attributable to this redundancy rather than to a physical trade-off between network strength and propagation pathways. The consistently supported reading is the single direction that the model associates reduced global transfer capacity with larger predicted cascades; establishing the underlying mechanism would require a controlled physical study rather than feature attribution alone.}

\section{Machine Learning Framework}
\subsection{Machine learning models} The proposed cascade size prediction framework integrates bagging (Random Forest) \add{ and} boosting (AdaBoost, Gradient Boosting, XGBoost, LightGBM, CatBoost) to model cascade severity prediction.

Random Forest \cite{breiman2001random} aggregates decision trees grown on bootstrap samples with random feature subsets. The five boosting learners differ in how successive weak learners are fitted: AdaBoost \cite{freund1997decision} reweights misclassified samples; Gradient Boosting \cite{friedman2001greedy} fits each stage to the gradient of a differentiable loss; XGBoost \cite{chen2016xgboost} adds regularisation and efficient sparse handling; LightGBM \cite{ke2017lightgbm} uses histogram-based leaf-wise growth; and CatBoost \cite{prokhorenkova2018catboost} uses ordered boosting with symmetric trees to limit prediction shift. All six are standard implementations used without modification, and each is tuned within every training fold as described in Section~4.2.

\subsection{Hyperparameter optimisation and leakage control}
To achieve optimal predictive performance, hyperparameters of all ML models were tuned using Randomized Search Cross-Validation. Unlike exhaustive grid search, randomized search samples a fixed number of parameter combinations from predefined distributions, enabling efficient exploration of large hyperparameter spaces with reduced computational cost.

For each model, a set of candidate hyperparameters was defined based on prior knowledge and empirical considerations. \add{During optimization, 40 random combinations were evaluated using an inner 3-fold cross-validation nested within each outer training fold. The search ranges are scaled to the size of the dataset: shallower trees, fewer estimators and larger minimum leaf sizes are used for the small wind-uncertainty datasets. Because SMOTE already balances the training partition, class-reweighting hyperparameters are excluded from the search spaces to avoid correcting the imbalance twice.} The objective function for model selection was the macro-averaged F1-score, which is suitable for imbalanced classification problems.

The optimal hyperparameter set $\theta^*$ is obtained as:
\begin{equation}
\theta^* = \arg\max_{\theta \in \Theta} \; \text{F1}_{macro}(\theta)
\end{equation}
where $\Theta$ denotes the hyperparameter search space. \blu{This criterion favours balanced performance across the two classes. It does not by itself ensure generalisation to unseen contingencies. Section~5 assesses that by group-wise validation.}

 \br{All data-dependent preprocessing is confined to the training fold, as described in Section~3.4.} \add{Feature selection is likewise nested: the permutation-importance ranking that determines the three- and four-feature subsets is recomputed from each outer training fold alone, so that no ranking is ever informed by a validation label. All performance figures reported in Section~5 are therefore obtained without any global preprocessing or selection step.}

\subsection{Evaluation metrics and statistical testing}
Performance is assessed by accuracy, $(TP+TN)/(TP+TN+FP+FN)$, by the macro-averaged F1-score, the unweighted mean over classes of the harmonic mean of precision $TP/(TP+FP)$ and recall $TP/(TP+FN)$, and by AUC-ROC, the probability that a randomly chosen positive instance is ranked above a randomly chosen negative one. Accuracy alone is misleading on imbalanced data, and macro F1 is therefore used as the primary metric because it weights the minority class equally with the majority.

\add{In addition to the aggregate metrics, class-wise precision and recall and the pooled confusion matrix are reported so that performance on the minority class is visible rather than absorbed into an overall accuracy figure. Differences between models are assessed for statistical significance on identical folds using the Wilcoxon signed-rank test together with the Nadeau--Bengio corrected resampled $t$-test, which accounts for the overlap between training partitions in repeated $K$-fold cross-validation and which the uncorrected paired $t$-test would otherwise understate. Holm's step-down procedure is applied to control the family-wise error rate across the 15 pairwise comparisons in each configuration. The same paired tests are used to decide whether the four-feature configuration improves on the three-feature one.}

\section{Results and Discussion}
\br{The six classifiers are evaluated on the top three and four features, under both protocols of Section~3.4.} \orng{Group-wise cross-validation is the primary protocol for every generalisation claim made in this section; the stratified figures are retained alongside it because the gap between the two is itself one of the findings.} The predictive performance of the evaluated classifiers under load and wind uncertainty for $N\!-\!1$ and $N\!-\!2$ contingencies is summarized in Table~\ref{tab:performance}.

\begin{table}[htbp]
\centering
\caption{\add{Six classifiers at three and four features.}
\br{Last two columns: group-wise macro F1.}}
\label{tab:performance}
\renewcommand{\arraystretch}{1.15}
\setlength{\tabcolsep}{4pt}
\small
\add{\begin{tabular}{lcccccccc}
\hline
\textbf{Model} & \multicolumn{3}{c}{\textbf{Stratified, 3F}} & \multicolumn{3}{c}{\textbf{Stratified, 4F}} & \multicolumn{2}{c}{\br{\textbf{Group CV}}} \\
\cline{2-9}
 & \textbf{Acc (\%)} & \textbf{F1} & \textbf{AUC} & \textbf{Acc (\%)} & \textbf{F1} & \textbf{AUC} & \br{\textbf{F1 3F}} & \br{\textbf{F1 4F}} \\
\hline
\multicolumn{9}{l}{\textit{$N\!-\!1$ Load}} \\
\hline
RF   & 80.98 & \textbf{0.798} & \textbf{0.890} & 82.30 & 0.809 & \red{\textbf{0.899}} & \br{0.578} & \br{0.555} \\
GB   & 80.74 & 0.794 & 0.879 & 82.25 & 0.809 & 0.893 & \br{0.556} & \br{0.562} \\
Ada  & 75.76 & 0.749 & 0.834 & 75.99 & 0.751 & 0.843 & \br{\textbf{0.594}} & \br{\textbf{0.606}} \\
XGB  & 80.72 & 0.795 & 0.883 & 82.17 & 0.808 & 0.896 & \br{0.584} & \br{0.589} \\
LGBM & 79.90 & 0.785 & 0.878 & 81.23 & 0.798 & 0.888 & \br{0.570} & \br{0.554} \\
Cat  & \textbf{81.05} & 0.797 & 0.886 & \textbf{82.77} & \textbf{0.814} & 0.898 & \br{0.559} & \br{0.575} \\
\hline
\multicolumn{9}{l}{\textit{$N\!-\!2$ Load}} \\
\hline
RF   & \textbf{79.25} & \textbf{0.786} & \textbf{0.878} & \textbf{81.24} & \textbf{0.806} & \textbf{0.897} & \br{0.712} & \br{0.709} \\
GB   & 78.14 & 0.777 & 0.869 & 79.92 & 0.794 & 0.886 & \br{\textbf{0.716}} & \br{\textbf{0.711}} \\
Ada  & 72.18 & 0.720 & 0.802 & 72.19 & 0.720 & 0.811 & \br{0.709} & \br{0.709} \\
XGB  & 78.23 & 0.777 & 0.869 & 80.15 & 0.796 & 0.889 & \br{0.708} & \br{0.705} \\
LGBM & 78.16 & 0.777 & 0.869 & 80.45 & 0.799 & 0.890 & \br{0.709} & \br{0.704} \\
Cat  & 78.08 & 0.776 & 0.868 & 79.98 & 0.795 & 0.887 & \br{0.711} & \br{0.706} \\
\hline
\multicolumn{9}{l}{\textit{$N\!-\!1$ Wind}} \\
\hline
RF   & 83.79 & 0.756 & 0.847 & 84.32 & 0.763 & \textbf{0.842} & \br{\textbf{0.839}} & \br{\textbf{0.770}} \\
GB   & 85.47 & 0.773 & 0.825 & 84.74 & 0.762 & 0.815 & \br{0.786} & \br{0.741} \\
Ada  & 85.16 & 0.767 & 0.820 & \textbf{85.16} & \textbf{0.767} & 0.821 & \br{0.779} & \br{0.752} \\
XGB  & 84.74 & 0.760 & \red{\textbf{0.849}} & 83.68 & 0.746 & 0.835 & \br{0.761} & \br{0.757} \\
LGBM & 83.89 & 0.756 & 0.822 & 84.74 & 0.766 & 0.822 & \br{0.755} & \br{0.736} \\
Cat  & \textbf{85.89} & \textbf{0.777} & 0.834 & 84.95 & 0.762 & 0.809 & \br{0.789} & \br{0.758} \\
\hline
\multicolumn{9}{l}{\textit{$N\!-\!2$ Wind}} \\
\hline
RF   & \textbf{87.88} & \textbf{0.817} & \textbf{0.915} & \textbf{87.60} & \textbf{0.814} & \textbf{0.917} & \br{\textbf{0.815}} & \br{\textbf{0.816}} \\
GB   & 86.87 & 0.805 & 0.908 & 87.23 & 0.811 & 0.912 & \br{0.805} & \br{0.800} \\
Ada  & 81.10 & 0.746 & 0.866 & 81.22 & 0.747 & 0.867 & \br{0.750} & \br{0.746} \\
XGB  & 86.52 & 0.801 & 0.905 & 86.49 & 0.801 & 0.909 & \br{0.796} & \br{0.794} \\
LGBM & 86.30 & 0.799 & 0.904 & 86.46 & 0.801 & 0.908 & \br{0.800} & \br{0.804} \\
Cat  & 86.71 & 0.803 & 0.909 & 86.60 & 0.804 & 0.911 & \br{0.799} & \br{0.799} \\
\hline
\end{tabular}}

\add{\begin{minipage}{\linewidth}\footnotesize
Mean over 25 outer folds. Stratified F1 half-widths $\le 0.011$, $0.003$,
$0.039$, $0.008$ in scenario order. \br{Grouped, they reach $\pm 0.187$ and
$\pm 0.182$ for the $N\!-\!1$ cases, where no ordering is supportable. Best per column in bold.}
\end{minipage}}
\end{table}

\subsection{Load and wind variation scenarios}

\add{Under the conventional stratified validation with fold-wise preprocessing, macro F1-scores lie between $0.72$ and $0.82$ and AUC-ROC between $0.80$ and $0.92$ across all four scenarios (Table~\ref{tab:performance}). The best configurations are CatBoost with four features for $N\!-\!1$ load ($82.77\%$ accuracy, F1 $=0.814$, AUC $=0.898$), Random Forest with four features for $N\!-\!2$ load ($81.24\%$, $0.806$, $0.897$), CatBoost with three features for $N\!-\!1$ wind ($85.89\%$, $0.777$, $0.834$) and Random Forest \red{with three features} for $N\!-\!2$ wind ($87.88\%$, $0.817$, $0.915$). Estimates obtained when feature ranking, normalisation or oversampling is applied to the complete dataset before splitting are appreciably higher --- by roughly nine percentage points of accuracy on the load-uncertainty datasets in our own trials --- which is why the nested protocol is adopted throughout.}

\orng{Repeating the same six-model comparison under group-wise validation gives a lower picture, and it is this one on which the paper's generalisation claims rest.} \br{The grouped macro F1 of every model is given in the last two columns of Table~\ref{tab:performance}.} \orng{The best macro F1 per scenario becomes $0.606$ $[0.427,\,0.785]$ for $N\!-\!1$ load (AdaBoost, four features), $0.716$ $[0.680,\,0.752]$ for $N\!-\!2$ load (Gradient Boosting, three features), $0.839$ $[0.702,\,0.975]$ for $N\!-\!1$ wind (Random Forest, three features) and $0.816$ $[0.806,\,0.827]$ for $N\!-\!2$ wind (Random Forest, four features). The best model is not the same under the two protocols, and in the two $N\!-\!1$ scenarios the intervals are too wide for any ordering among the six learners to be supportable.}

\add{Confidence intervals scale with dataset size rather than with uncertainty source: the $95\%$ CI half-width on accuracy is at most $0.30$ points for $N\!-\!2$ load ($N=27757$) but reaches $2.57$ points for $N\!-\!1$ wind ($N=190$). Differences between models are frequently not significant: after Holm correction, $5$ of $15$ pairwise comparisons reach $\alpha=0.05$ for $N\!-\!1$ load with four features, $9$ of $15$ for $N\!-\!2$ load, $5$ of $15$ for $N\!-\!2$ wind, and none for $N\!-\!1$ wind --- the expected consequence of comparing six models on $190$ samples. The consistent exception is AdaBoost, significantly worse than the other learners in both load scenarios. Table~\ref{tab:significance} gives the Holm-adjusted $p$-values of the best model against each competitor; only for $N\!-\!2$ load is a single model separable from all five others.}

\begin{figure}[htbp]
\centering
\add{\includegraphics[width=3.5in]{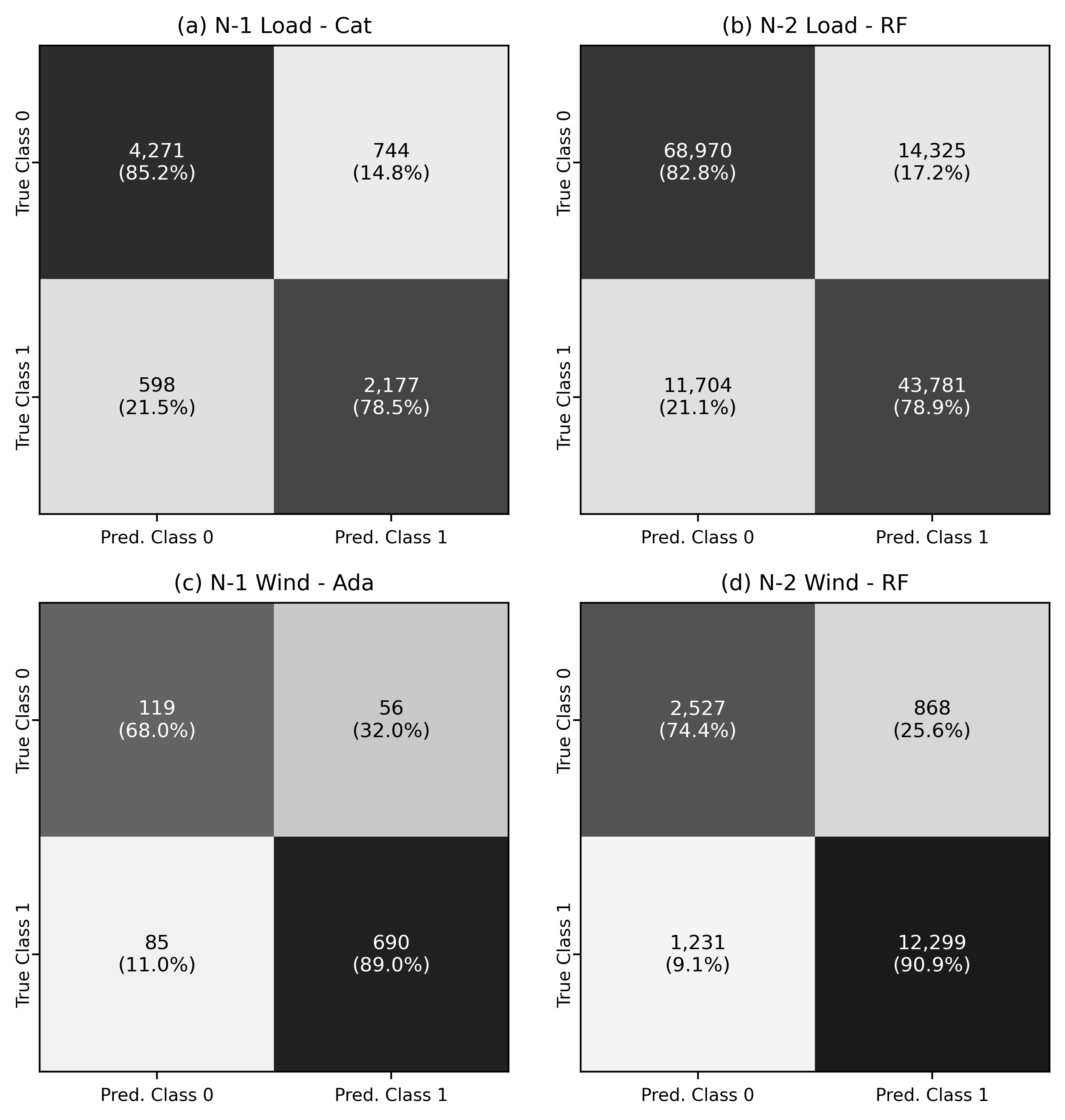}}
\caption{\add{Confusion matrices, 25 stratified folds, best four-feature model per scenario.}}
\label{fig:confusion}
\vspace{-4mm}
\end{figure}

\add{Class-wise metrics show that the two classes are not predicted equally well. For $N\!-\!2$ load with four features, Random Forest attains precision and recall of $0.855$ and $0.828$ on Class~0 but $0.754$ and $0.789$ on Class~1, so roughly one in five propagating cascades is missed. The pattern reverses under wind uncertainty, where Class~1 is the majority: for $N\!-\!2$ wind the same model reaches $0.934$ precision and $0.909$ recall on Class~1 but only $0.674$ and $0.744$ on Class~0. High aggregate accuracy in the wind scenarios therefore partly reflects the $80\%$ prevalence of Class~1 rather than uniformly good discrimination, which is why macro F1 rather than accuracy is the primary metric throughout. The corresponding confusion matrices are shown in Fig.~\ref{fig:confusion}.}

\add{Comparison with non-topological baselines confirms that the graph-theoretic features carry predictive content beyond the class prior (Table~\ref{tab:baselines}). A majority-class classifier reaches macro F1 of $0.375$--$0.392$ on the load datasets and \br{$0.444$--$0.449$} on the wind datasets, and a stratified random classifier attains AUC $\approx 0.50$ by construction. Logistic regression on the same four features reaches F1 $=0.53$--$0.67$, and a $k$-nearest-neighbour classifier $0.68$--$0.79$, both below the tuned tree ensembles. \orng{A direct operational baseline built from line-loading aggregates is reported in Section~5.3 and Table~\ref{tab:loadingbase}.}}

\add{To separate the contribution of the features from that of the learning algorithms, Table~\ref{tab:baselines} also reports the simplest possible classifier: a single cut-point on one feature, with the threshold and its direction fitted on each training fold and applied unchanged to the held-out fold. The best such rule attains macro F1 of $0.612$, $0.655$, $0.706$ and $0.653$ for $N\!-\!1$ load, $N\!-\!2$ load, $N\!-\!1$ wind and $N\!-\!2$ wind, against $0.814$, $0.806$, $0.767$ and $0.814$ for the \br{best \red{four-feature} tuned model in each scenario (CatBoost, Random Forest, AdaBoost and Random Forest respectively)} on the same folds. The multivariate models therefore add between $0.061$ and $0.202$ macro F1 over the best univariate rule.}

\add{Two observations follow. First, the relation between a spectral metric and cascade severity is not monotone: spectral radius ranks highest by fold-wise permutation importance in both load scenarios, yet a single cut-point on it reaches only $0.521$ macro F1 for $N\!-\!1$ load, against $0.738$ when it is combined with natural connectivity (Table~\ref{tab:ablation}), so the gain arises from interaction rather than from either metric alone. Second, the direction of the univariate rule reverses between scenarios --- Class~1 corresponds to low spectral radius in three scenarios but to high spectral radius for $N\!-\!2$ wind --- consistently across all $25$ folds. The fitted cut-points are stable within a scenario but differ between them, so any physical reading of these signs, and any operating point derived from them, is specific to a contingency class and uncertainty source rather than transferable.}

\subsection{Comparison between $N\!-\!1$ and $N\!-\!2$ contingencies}
\blu{The two contingency classes are distinct datasets that share no fold partition. They cannot be compared with the paired tests used elsewhere in this section, so they are compared by their $95\%$ confidence intervals. The comparison uses Random Forest with three features under stratified validation (Table~\ref{tab:performance}). Under load variation, macro F1 is $0.798$ for $N\!-\!1$ and $0.786$ for $N\!-\!2$, so $N\!-\!2$ shows no improvement. Under wind variation, macro F1 rises from $0.756$ $[0.725,\,0.787]$ for $N\!-\!1$ to $0.817$ $[0.810,\,0.824]$ for $N\!-\!2$, and AUC-ROC from $0.847$ to $0.915$. These intervals do not overlap. This stratified gain does not, however, survive stricter validation. Under the line-disjoint partition below, $N\!-\!2$ wind falls to $0.633$ (Table~\ref{tab:linedisjoint}). This is below the group-wise $N\!-\!1$ wind figure of $0.770$ (Table~\ref{tab:groupcv}). The $N\!-\!2$ results are therefore not claimed to be better than the $N\!-\!1$ results.}

\add{These narrower intervals do not rest on a correspondingly larger body of independent evidence. The $N\!-\!2$ events are the $\binom{41}{2}$ pairings of the same $41$ lines, so the distinct structural units number $41$ rather than $820$, and an interval computed as though the $677$ usable pairs were independent draws is narrower than the evidence warrants. The group-wise validation of Table~\ref{tab:groupcv} removes the repetition of a contingency across operating scenarios but treats each pair as its own group, leaving this overlap unaddressed; a line-disjoint partitioning is required.}

\orng{That partitioning confirms the concern (Table~\ref{tab:linedisjoint}). The $41$ lines rather than the $820$ pairs are partitioned: a pair enters the test partition only if both of its lines are held out and the training partition only if neither is, so no line appears on both sides of a split, at the cost of discarding \br{about a third of the pairs in every fold}. Macro F1 falls to $0.546$ $[0.513,\,0.580]$ for $N\!-\!2$ load and $0.633$ $[0.607,\,0.658]$ for $N\!-\!2$ wind, so the $N\!-\!2$ \red{load} results carry a two-stage inflation rather than one\red{ ($0.806 \rightarrow 0.709 \rightarrow 0.546$), whereas for $N\!-\!2$ wind the whole fall occurs at the second stage ($0.814 \rightarrow 0.816 \rightarrow 0.633$).} For $N\!-\!2$ wind contingency-wise grouping had left performance essentially unchanged, so it is the overlap between pairs sharing a line, not the repetition of a contingency across operating scenarios, that was carrying the apparent result.}

\add{The comparison between stratified and group-wise cross-validation is the more consequential one for the \red{load scenarios} (Table~\ref{tab:groupcv}). \br{Under grouping,} macro F1 for $N\!-\!1$ load falls from $0.809$ to $0.555$ and for $N\!-\!2$ load from $0.806$ to $0.709$, whereas the wind scenarios are essentially unaffected ($0.763 \rightarrow 0.770$ and $0.814 \rightarrow 0.816$). The interpretation is direct: each load contingency is repeated across $41$ PEM scenarios, so under stratified splitting near-duplicate versions of the same outage appear on both sides of the split and inflate the apparent performance; the wind datasets contain only five scenarios per contingency. Under grouped validation no pairwise model difference is statistically significant in either load scenario, and conclusions about generalisation to unseen contingencies should be based on \blu{the group-wise columns of Table~\ref{tab:performance} and on Table~\ref{tab:groupcv}, not on the stratified columns}.}

\blu{The higher stratified $N\!-\!2$ score under wind variation reflects the data, not lower physical severity. The $N\!-\!2$ case has far more events per scenario (820 line pairs against 41 single lines). Its wind \red{dataset} is therefore much larger ($3385$ against $190$ usable samples). This alone explains most of the gap and the fivefold narrower intervals. Greater system stress also pushes cascades more clearly into Class~0 or Class~1. This leaves fewer ambiguous events near the class boundary of 4. The \red{SHAP values of the} spectral metrics also spread more widely under $N\!-\!2$ (Fig.~\ref{fig: n1n2}(c)--(d)). These factors explain the stratified gap only. They do not imply better generalisation to unseen $N\!-\!2$ events.}

\begin{table}[htbp]
\centering
\caption{\add{Best model against every other (four features, stratified CV). Holm-adjusted Nadeau--Bengio $p$-values; bold is $p<0.05$.}}
\label{tab:significance}
\renewcommand{\arraystretch}{1.2}
\setlength{\tabcolsep}{4pt}
\small
\add{\begin{tabular}{llcccccc}
\hline
\textbf{Scenario} & \textbf{Best model} & \textbf{RF} & \textbf{GB} & \textbf{Ada} & \textbf{XGB} & \textbf{LGBM} & \textbf{Cat} \\
\hline
$N\!-\!1$ Load & CatBoost      & 1.000 & 1.000 & \textbf{0.0004} & 1.000 & 0.121 & -- \\
$N\!-\!2$ Load & Random Forest & --    & \textbf{0.0002} & \textbf{$<$0.0001} & \textbf{0.0011} & \textbf{0.0092} & \textbf{0.0033} \\
$N\!-\!1$ Wind & AdaBoost      & 1.000 & 1.000 & --    & 1.000 & 1.000 & 1.000 \\
$N\!-\!2$ Wind & Random Forest & --    & 1.000 & \textbf{$<$0.0001} & 0.827 & 0.235 & 0.749 \\
\hline
\end{tabular}}
\end{table}

\begin{table}[htbp]
\centering
\caption{\add{Effect of group-wise validation, grouping by contingency (Random Forest, four features).}}
\label{tab:groupcv}
\renewcommand{\arraystretch}{1.2}
\setlength{\tabcolsep}{5pt}
\small
\add{\begin{tabular}{lcccccc}
\hline
\textbf{Scenario} & \multicolumn{2}{c}{\textbf{Stratified CV}} & \multicolumn{2}{c}{\textbf{Group CV}} & \multicolumn{2}{c}{\textbf{Change}} \\
\cline{2-7}
 & \textbf{Acc (\%)} & \textbf{F1} & \textbf{Acc (\%)} & \textbf{F1} & \textbf{Acc} & \textbf{F1} \\
\hline
$N\!-\!1$ Load & 82.30 & 0.809 & 59.25 & 0.555 & $-23.1$ & $-0.254$ \\
$N\!-\!2$ Load & 81.24 & 0.806 & 71.82 & 0.709 & $-9.4$  & $-0.097$ \\
$N\!-\!1$ Wind & 84.32 & 0.763 & 85.36 & 0.770 & $+1.0$  & $+0.007$ \\
$N\!-\!2$ Wind & 87.60 & 0.814 & 87.83 & 0.816 & $+0.2$  & $+0.002$ \\
\hline
\end{tabular}}
\end{table}

\begin{table}[htbp]
\centering
\caption{\add{Resampling ablation, identical stratified folds (Random Forest, four features). Macro F1 / minority-class recall.}}
\label{tab:resampling}
\renewcommand{\arraystretch}{1.2}
\setlength{\tabcolsep}{4pt}
\small
\add{\begin{tabular}{lcccc}
\hline
\textbf{Strategy} & \textbf{$N\!-\!1$ Load} & \textbf{$N\!-\!2$ Load} & \textbf{$N\!-\!1$ Wind} & \textbf{$N\!-\!2$ Wind} \\
\hline
No resampling       & \red{\textbf{0.816}} / 0.731 & \red{\textbf{0.807}} / 0.748 & 0.770 / 0.577 & \red{\textbf{0.830}} / 0.654 \\
Class-weighted RF   & 0.814 / 0.724 & 0.806 / 0.744 & 0.781 / 0.571 & 0.828 / 0.645 \\
Random oversampling & 0.813 / 0.763 & \red{\textbf{0.807}} / 0.775 & \textbf{0.796} / 0.680 & 0.826 / 0.701 \\
SMOTE ($k=3$)       & 0.814 / \textbf{0.787} & 0.806 / \textbf{0.788} & 0.762 / \textbf{0.697} & 0.817 / \textbf{0.746} \\
\hline
\end{tabular}}

\add{\begin{minipage}{\linewidth}\footnotesize
Untuned Random Forest (500 trees), so rows compare with one another but not with
Table~\ref{tab:performance}. The bottom row is used throughout Section~5.
\end{minipage}}
\end{table}

\subsection{Impact of feature augmentation}

\blu{Under stratified validation,} feature augmentation from three features (3F) to four features (4F) improves performance in load variation scenarios. Under both $N\!-\!1$ and $N\!-\!2$ contingencies (Table \ref{tab:performance}), adding the fourth feature, degMax\_post, improves accuracy, F1-score and AUC-ROC across most models. \add{Paired tests on identical folds \red{of the untuned Random Forest (Table~\ref{tab:ablation})} confirm that these gains are statistically significant: macro F1 rises from $0.804$ to $0.814$ for $N\!-\!1$ load (Wilcoxon $p=0.003$, paired $t$ $p=0.002$) and from $0.786$ to $0.806$ for $N\!-\!2$ load ($p<0.001$), though they are small in absolute terms ($+0.010$ and $+0.020$). The confidence intervals of the two configurations overlap, but because the comparison is paired across identical folds the paired test rather than interval separation is the appropriate criterion.}

\orng{This gain does not, however, survive group-wise validation. In the right-hand panel of Table~\ref{tab:ablation} the three-feature configuration equals or exceeds the four-feature one in three of the four scenarios, and the one positive difference ($N\!-\!2$ load, $+0.003$) lies inside its own confidence interval. The stratified gain is attributable to the same contingency repetition that inflates the absolute figures. \blu{Maximum degree counts the lines at the most connected bus. It is the same in every operating scenario of a given outage. It therefore helps identify which contingency a sample belongs to when near-duplicates straddle the split, and ceases to help when they do not. The three-feature configuration is accordingly preferred for generalisation. Tables~\ref{tab:significance}, \ref{tab:groupcv} and \ref{tab:linedisjoint} and Fig.~\ref{fig:confusion} report the four-feature model.}}
For wind variation scenarios the impact is mixed: some models show slight improvements in AUC-ROC, while changes in accuracy and F1-score remain small or occasionally decrease. \add{The change is not statistically significant in either contingency class ($\Delta$F1 $=+0.0004$, $p=0.82$ for $N\!-\!1$ wind; $\Delta$F1 $=+0.0002$, $p=0.84$ for $N\!-\!2$ wind), so under wind uncertainty the four-feature configuration is neither better nor worse than the three-feature one.}

\add{A feature ablation clarifies where the predictive signal originates (Table~\ref{tab:ablation}). Using the two spectral metrics alone already yields macro F1 of $0.74$--$0.79$, whereas the three centrality metrics alone collapse to $0.52$--$0.58$; adding closeness centrality to the spectral pair raises F1 by $0.01$--$0.07$, adding maximum degree gives the further \blu{stratified} gain quantified above for load scenarios only, and retaining all five features provides no advantage over the four-feature set in any scenario. \blu{Among the five graph features,} the predictive content therefore resides principally in the power-flow-weighted spectral metrics. \blu{This ablation only partly separates topological from flow-dependent features. The two degree measures use the unweighted graph, while closeness and the two spectral metrics use the weighted one. The centrality-only set mixes both kinds, so it is not a clean topology-only comparison.}}

\br{A direct operational baseline addresses whether the spectral transformation adds information beyond simple line-loading variables, which the five features of Table~\ref{tab:ablation} cannot answer, the degree measures carrying no loading magnitude. Six operational quantities were therefore computed from the same post-contingency snapshot that supplies the adjacency matrix, using the apparent flow $u_l=\sqrt{p_{fl}^{2}+q_{fl}^{2}}/\mathrm{RATE\_A}_l$ that the tripping test of Section~3.2.1 acts on: its maximum, mean, standard deviation and ninetieth percentile over the in-service lines, the number of lines with $u_l>0.80$, and the minimum continuous-rating headroom $\min_l(1-u_l)$. Only five are independent, since the last equals $1-\max_l u_l$.}

\br{On identical group-wise folds these outperform the two spectral metrics in every scenario, by $0.115$ to $0.151$ macro F1, and the loading-only model exceeds every group-wise configuration reported elsewhere in this paper (Table~\ref{tab:loadingbase}). Adding the spectral metrics on top changes macro F1 by $-0.034$, $+0.023$, $+0.010$ and $+0.004$, so their contribution is inconsistent and small.}

\br{At matched dimensionality the ordering reverses: two loading features, maximum and mean, reach $0.536$, $0.670$, $0.705$ and $0.764$ against $0.627$, $0.714$, $0.740$ and $0.794$ for the spectral pair. The six-feature advantage therefore rests on the three distributional features (standard deviation, ninetieth percentile and count above $0.80$) which retain the upper tail of the loading vector.}

\yel{Table~\ref{tab:loadingbase} is computed on group-wise folds only. For the $N\!-\!2$ scenarios the line-disjoint partition of Table~\ref{tab:linedisjoint} lowered macro F1 well below its group-wise value, so these figures are subject to the same inflation and the margin between the two feature groups is not established under the stricter partition. Extending the comparison is not feasible: \red{each line-disjoint test fold contains only $28$--$36$ of the $820$ pairs per operating scenario}, too few to power a four-way feature comparison.}

\br{This is partly structural. Both groups derive from the same power-flow solution, but the spectral metrics compress the active-power loading vector into two eigenvalue statistics that respond only weakly to its upper tail, whereas the cascade label is generated by thresholding precisely that tail. We do not claim this isolates the cause, since $u_l$ also carries reactive power that the spectral features never see; recomputing the baseline from active power alone would separate the two, and \yel{Section~\ref{sec:limitations} notes} it as the natural next step. Two qualifications remain: the maximum loading partly reads the label rule, since whether it exceeds $1.25$ decides whether any line trips at the first stage; and the weighted adjacency matrix cannot be built without the per-line flows, so the spectral metrics are not the cheaper option, only the more compressed one. We therefore report the graph-spectral approach as predictive but not competitive as a standalone representation.} \blu{The validation analysis of Section~5.2 remains the study's most consequential methodological finding, as stated in Section~1.2.}

\begin{table}[htbp]
\centering
\caption{\add{Feature ablation, macro F1,} \orng{both protocols.} \br{Untuned Random Forest, so not comparable with Table~\ref{tab:performance}.}}
\label{tab:ablation}
\renewcommand{\arraystretch}{1.2}
\setlength{\tabcolsep}{3pt}
\small
\begin{tabular}{lcccccccc}
\hline
\textbf{Feature set} & \multicolumn{4}{c}{\add{\textbf{Stratified CV}}} & \multicolumn{4}{c}{\orng{\textbf{Group CV}}} \\
\cline{2-9}
 & \textbf{N1-L} & \textbf{N2-L} & \textbf{N1-W} & \textbf{N2-W}
 & \textbf{N1-L} & \textbf{N2-L} & \textbf{N1-W} & \textbf{N2-W} \\
\hline
Spectral only (2F)   & \add{0.738} & \add{0.741} & \add{0.752} & \add{0.794} & \orng{0.627} & \orng{0.714} & \orng{0.740} & \orng{0.794} \\
Centrality only (3F) & \add{0.580} & \add{0.537} & \add{0.518} & \add{0.542} & \orng{0.497} & \orng{0.525} & \orng{0.513} & \orng{0.540} \\
Top-3 (3F)           & \add{0.804} & \add{0.786} & \add{0.761} & \add{0.816} & \orng{\textbf{0.632}} & \orng{0.721} & \orng{\textbf{0.774}} & \orng{\textbf{0.813}} \\
Top-4 (4F)           & \red{0.814} & \add{\textbf{0.806}} & \add{\textbf{0.762}} & \add{\textbf{0.817}} & \orng{0.592} & \orng{\textbf{0.724}} & \orng{0.769} & \orng{0.811} \\
All (5F)             & \red{\textbf{0.815}} & \red{\textbf{0.806}} & \red{\textbf{0.762}} & \add{0.813} & \orng{0.582} & \red{\textbf{0.724}} & \orng{0.763} & \orng{0.810} \\
\hline
\end{tabular}

\orng{\begin{minipage}{\linewidth}\footnotesize
Mean over 25 outer folds. Under grouping the three-feature set equals or exceeds
the four-feature set in three of four scenarios. Best per column in bold.
\end{minipage}}
\end{table}

\begin{table}[htbp]
\centering
\caption{\orng{Line-disjoint cross-validation, $N\!-\!2$ scenarios: a pair is tested only if both its lines are held out (Macro F1}\blu{, Random Forest, four features}\orng{)}}
\label{tab:linedisjoint}
\renewcommand{\arraystretch}{1.2}
\setlength{\tabcolsep}{4pt}
\small
\orng{\begin{tabular}{lccccccc}
\hline
\textbf{Scenario} & \textbf{Stratified} & \textbf{Group} & \textbf{Line-disjoint} & \textbf{Folds} & \textbf{Train $n$} & \textbf{Test $n$} & \textbf{Lines held} \\
\hline
$N\!-\!2$ Load & 0.806 & 0.709 & 0.546 $[0.513,\,0.580]$ & 25 & 17{,}662 & 1{,}009 & 8/9 \\
$N\!-\!2$ Wind & 0.814 & 0.816 & 0.633 $[0.607,\,0.658]$ & 25 & 2{,}154  & 123   & 8/9 \\
\hline
\end{tabular}}

\orng{\begin{minipage}{\linewidth}\footnotesize
Sizes are means over 25 folds. \br{Eight held-out lines admit only
$\binom{8}{2}=28$ of 820 pairs, hence the small test folds.} The intervals
describe fold-to-fold variation, not independent-sample intervals.
\end{minipage}}
\end{table}

\begin{table}[htbp]
\centering
\caption{\br{Loading baseline against the spectral metrics, identical group-wise folds (untuned Random Forest). Macro F1; feature sets in Section~5.3.}}
\label{tab:loadingbase}
\renewcommand{\arraystretch}{1.2}
\setlength{\tabcolsep}{4pt}
\small
\orng{\begin{tabular}{lcccc}
\hline
\textbf{Feature set} & \textbf{$N\!-\!1$ Load} & \textbf{$N\!-\!2$ Load} & \textbf{$N\!-\!1$ Wind} & \textbf{$N\!-\!2$ Wind} \\
\hline
\br{Spectral only (2F)}         & \br{0.627} & \br{0.714} & \yel{0.740} & \br{0.794} \\
\br{Loading only (2F)}          & \br{0.536} & \br{0.670} & \br{0.705} & \br{0.764} \\
\br{Loading 2F $+$ spectral (4F)} & \br{0.652} & \br{0.830} & \br{0.772} & \br{0.870} \\
\br{Loading only (6F)}          & \br{\textbf{0.742}} & \br{0.865} & \br{0.890} & \br{0.934} \\
\br{Loading 6F $+$ spectral (8F)} & \br{0.708} & \br{\textbf{0.888}} & \br{\textbf{0.900}} & \br{\textbf{0.938}} \\
\hline
\end{tabular}}
\end{table}

\begin{table}[htbp]
\centering
\caption{\red{Baselines and reference classifiers, stratified folds,} \add{macro F1 / AUC-ROC.} \br{Threshold rules use one fold-fitted cut-point; dummies use the true prevalences.}}
\label{tab:baselines}
\renewcommand{\arraystretch}{1.2}
\setlength{\tabcolsep}{3pt}
\small
\add{\begin{tabular}{lcccc}
\hline
\textbf{Classifier} & \textbf{$N\!-\!1$ Load} & \textbf{$N\!-\!2$ Load} & \textbf{$N\!-\!1$ Wind} & \textbf{$N\!-\!2$ Wind} \\
\hline
Majority class       & 0.392 / 0.500 & 0.375 / 0.500 & \br{0.449} / 0.500 & \br{0.444} / 0.500 \\
Stratified random    & 0.493 / 0.501 & 0.496 / 0.502 & \br{0.500} / 0.492 & \br{0.500} / 0.502 \\
Single threshold on SpecR\_Post & 0.521 / 0.555 & 0.655 / 0.679 & 0.640 / 0.602 & 0.632 / 0.624 \\
Single threshold on NatC\_Post  & 0.557 / 0.540 & 0.597 / 0.595 & 0.706 / 0.591 & 0.653 / 0.630 \\
Best single threshold, any feature & 0.612 / 0.611 & 0.655 / 0.679 & 0.706 / 0.591 & 0.653 / 0.630 \\
Logistic regression  & 0.655 / 0.747 & 0.674 / 0.752 & 0.556 / 0.632 & 0.534 / 0.651 \\
$k$-NN ($k=15$)      & 0.789 / 0.885 & 0.791 / 0.882 & 0.677 / 0.795 & 0.750 / 0.891 \\
Random Forest (untuned)        & \textbf{0.814} / \textbf{0.903} & \textbf{0.806} / \textbf{0.897} & \textbf{0.762} / \textbf{0.834} & \textbf{0.817} / \textbf{0.920} \\
\hline
\end{tabular}}
\end{table}

\add{Computational cost is dominated by the nested hyperparameter search: mean training time per outer fold ranges from $0.6$~s (XGBoost, $N\!-\!1$ wind) to $293$~s (Gradient Boosting, $N\!-\!2$ load) on 13th Gen Intel(R) Core(TM) i9-13900K, while inference costs between $0.0008$ and $0.85$~ms per event, so screening all $820$ $N\!-\!2$ contingencies takes \red{under} one second for every model considered. These are offline costs on a $30$-bus system and \red{do not} establish real-time deployability on a transmission-scale network.}

\section{\add{Limitations and scope}}\label{sec:limitations}

\add{The evidence presented here is bounded in several respects, which we state
explicitly so that the conclusions are not read more broadly than the study
supports.}

\add{\textit{Validation and transferability.} All results are obtained on the MATPOWER case30 test system with 41 lines, and
neither the performance figures nor the feature ranking should be assumed to
transfer without re-validation: the leading feature already changes with the
uncertainty source within this single network. The same applies to the
classification boundary, which is a property of this cascade-size distribution
rather than a constant. The timings of Section~5.3 are offline costs on a
41-line system, and no end-to-end latency figure covering state estimation,
topology processing and feature extraction is available, so real-time
deployability is not demonstrated.}

\add{\textit{Simulation model and severity metric.} Cascades are generated exclusively by the fast-timescale operational layer of
OPA. The slow engineering timescale of load growth and network reinforcement is
not simulated, and dynamic stability, protection behaviour, hidden relay
failures, operator intervention and transient phenomena are not represented.
Cascade size captures neither shed load, islanding nor disturbance duration, and
is zero for an outage that fragments the network immediately, so the framework
discriminates self-arresting from propagating overload cascades rather than
predicting total collapse. Extending it would need a severity label based on shed
load or islanding and a cascade model solvable under fragmentation, which we
regard as the most useful direction for further work. The non-convergent events
of Section~3.4 are excluded structurally rather than at random, so the results
are silent about those contingencies.}

\add{\textit{Sample dependence.} The nominal counts of Table~\ref{tab:dataset}
overstate the independent information available, for three reasons: the point
estimate method yields a designed quadrature rather than random draws; each
contingency is repeated once per operating scenario; and the 820 $N\!-\!2$ events
are combinatorial pairings of the same 41 lines. \orng{Group-wise validation
(Table~\ref{tab:groupcv}) quantifies the second and line-disjoint validation
(Table~\ref{tab:linedisjoint}) the third; the first is quantified nowhere, so no
interval in this paper may be read as a sampling interval over the load and wind
distributions.}
The stratified figures should accordingly be read as optimistic, and the
$N\!-\!1$ wind results, resting on 190 usable events, carry intervals too wide to
separate any model from any other.}

\add{\textit{Data handling and uncertainty representation.} \br{For the reasons set out
in Section 3.4, random oversampling would be preferable to SMOTE in the two wind
scenarios \red{and wherever a discrete feature such as maximum degree is present}; SMOTE is retained here for consistency across all reported results.}
The uncertainty model assumes a piecewise-linear turbine power curve,
statistically independent wind sites, a fixed penetration level and a fixed load
coefficient of variation, and omits spatial and temporal correlation between wind
farms, forecast error and varying penetration.}

\add{\textit{Interpretation and omitted baselines.} SHAP attributions describe how
the trained classifiers use their inputs; they are not evidence of a causal
mechanism, and the power-flow interpretation in Section 3.5 remains a hypothesis
consistent with the attributions rather than a demonstrated result.} \br{\red{Three} comparisons remain absent: a graph-neural-network baseline, not
meaningfully trainable on the 190 usable samples of the $N\!-\!1$ wind dataset,
and the active-power loading baseline of Section 5.3, which would separate the
contribution of reactive power from that of the loading tail.} \yel{\red{The third} is
the loading-versus-spectral comparison of Table~\ref{tab:loadingbase} under the
line-disjoint partition: it is reported on group-wise folds only, and the
\red{$28$--$36$ pairs per operating scenario in each line-disjoint test fold} are too few to support it under the stricter
split, as noted in Section~5.3.}

 \section{Conclusion}

This article presents an ML-based framework for predicting cascade size in
wind-integrated power systems using graph-theoretic features derived from
post-contingency network topologies. By incorporating both load and wind
uncertainties under $N\!-\!1$ and $N\!-\!2$ contingency conditions, the study
\orng{evaluates cascading failure behaviour across four contingency and
uncertainty scenarios}.
\blu{The results show that the spectral features carry more predictive
information than the centrality metrics and the non-learning baselines of
Table~\ref{tab:baselines}. They carry less than the six line-loading statistics
of Table~\ref{tab:loadingbase}.} \add{They
enable useful prediction of cascade size on the 30-bus system studied (macro F1
of $0.78$--$0.82$ under repeated stratified validation)}\br{; under group-wise
validation the two load scenarios fall to $0.61$ and $0.72$ while the wind
scenarios \blu{do not fall ($0.84$ and $0.82$)}, and the $N\!-\!2$ cases
fall further, to $0.55$ and $0.63$, under a line-disjoint partition.}
\orng{The grouped and line-disjoint figures are the ones that bear on
generalisation; the $N\!-\!2$ results in particular rest on $677$ usable pairs
drawn from only $41$ distinct lines, and should not be read as more precise than
the $N\!-\!1$ results despite their narrower nominal intervals}. \blu{The gap
between stratified and stricter validation is the study's most consequential
methodological finding.} Spectral radius
and natural connectivity dominate cascade predictions across \br{$N\!-\!1$ and
$N\!-\!2$} scenarios\add{, with spectral radius ranking first under load
uncertainty and natural connectivity first under wind uncertainty}, where lower
spectral radius tends to \add{be associated by the model with} larger cascades.
\blu{All six learners are tree ensembles. Under group-wise validation, no
pairwise difference between them is significant in the two load scenarios.}
\add{The proposed methodology offers an interpretable screening tool for ranking
contingencies by likely cascade severity.} \yel{It is not, however, a cheaper one
	than the line-loading statistics of Section~5.3, which are computed from the same
	power-flow solution and outperform the spectral pair on group-wise folds.}
\add{Its conclusions are established for the
	MATPOWER case30 benchmark under simulated contingencies, and extending them to
	operational use would require validation on larger networks and evidence on
	end-to-end latency and deployment.}

\red{\section*{Data availability}
The simulated dataset and the code used in this study are shared on GitHub. }

\begin{singlespace}
\bibliography{ref1} 
\small{
\bibliographystyle{ieeetr}
}
\end{singlespace}

\end{document}